# Contactless Magnetic Field and Temperature Sensing by Magneto-Optical Diffraction from Labyrinth Domains

Jakub Zázvorka[1*], Martin Veis[1]

[1] Charles University, Faculty of Mathematics and Physics, Institute of Physics, Ke Karlovu 5, 121 16, Praha.

* corresponding author : jakub.zazvorka@matfyz.cuni.cz

## Abstract

Most magnetic field and temperature sensors require electrical contacts to a patterned sensing element and deliver a single observable parameter. A contactless alternative is provided by magneto-optical diffraction from the labyrinth domain state of a passive magnetic multilayer, which yields the magnetic field, its in-plane axis, and the temperature from a single optical measurement. A linearly polarized probe beam reflected from the magnetic domains produces a diffraction ring whose radial position encodes the average domain spacing and whose azimuthal intensity distribution encodes the domain orientation. In earlier magneto-optical sensors, the external field changes the domain structure, and the light intensity serves as the observable. In contrast, the geometry of the diffraction pattern itself serves here as the sensing observable, which is insensitive to intensity fluctuations and requires no real-space imaging of the domains. The radial position tracks the out-of-plane field with quasi-linear sensitivity of order one pixel per µT, and the temperature with a resolution better than 0.1 °C, as determined from the zero-field diffraction radius. A two-step protocol decouples the two quantities, allowing a single element to act as both magnetometer and thermometer. An added in-plane field component induces a twofold azimuthal anisotropy, extending the readout to two-dimensional vector-field sensing within the same element. With off-the-shelf, non-optimized components, a conservative detectivity of ~30 $nT/\sqrt{Hz}$ at 1 Hz is obtained at room temperature, close to the photon shot-noise limit of the readout. Because the sensing element contains no active electronics and can be read out remotely and, in principle, without imaging optics, the method is suitable for electromagnetically noisy environments where conventional magnetometers are difficult to deploy.

# 1. Introduction

Magnetic-field sensors are integral to modern industrial [1-3], biomedical [4, 5], and information technology applications, and their use continues to grow with the proliferation of Internet of Things devices, wearable electronics, and autonomous systems [6]. The applications span a wide range of operating points: from the detection of large stray fields through the quantification of moderate fields used in non-destructive testing, magnetic encoders, and current sensors, down to the resolution of weak biomagnetic and geomagnetic signals [1].

The very large and very small field amplitudes are well covered by well-established instruments: Hall effect and magnetoresistive devices at the mT level and above [2, 3], and optically pumped atomic-vapor magnetometers reaching $fT/\sqrt{Hz}$ detectivities at the opposite extreme [4]. The intermediate µT to nT range, which encompasses biomagnetic sensing, low-field NMR, and high-precision current sensing, remains an area of active development [6-8]. Tunneling magnetoresistance (TMR) sensors reach detectivities of tens of $nT/\sqrt{Hz}$ down to the $pT/\sqrt{Hz}$ at 1 Hz through structural and bias optimization [9-11], and sensors exploiting magnetic domain states or non-trivial textures have been demonstrated [12, 13]. Common to these architectures is the requirement for electrical contacts to a small, patterned sensing element, with associated noise sources and sensitivity to electromagnetic interference. Moreover, each element typically provides a single quantity, while the temperature, which affects the response of most magnetic sensors, must be measured separately. A passive, remotely read sensing element that measures magnetic field and temperature at once is therefore of interest wherever electrical contacts are undesirable, even at a moderate detectivity.

A complementary direction is contactless optical readout, in which the magnetic state of a sensor element is probed via interaction with light rather than via electrical leads. Magneto-optical indicator films have been used to image stray fields with micrometer resolution [14], and the harmonic content of magneto-optical hysteresis loops has been shown to provide temperature sensing in iron-garnet films [15]. Simultaneous imaging of the out-of-plane field and temperature with a field noise level of 0.15 $\mu T/\sqrt{Hz}$ [14], reconstruction of the field vector [16], and multiparametric sensing from the magnetization loop [17] have been demonstrated in garnet indicator films with perpendicular magnetic anisotropy. Field and temperature have recently been decoded from real-space images of the labyrinth texture by neural networks [18]. These approaches rely on real-space imaging or on the loop-integrated intensity, and the stochastic labyrinth configuration either limits the field resolution [14] or has to be decoded computationally [18]. More broadly, the magneto-optical Kerr effect itself has been established as a versatile probe of magnetic properties in thin films and spintronic devices [19-21]. Optical readout eliminates Joule heating as a noise source and physically decouples the sensing element from the readout chain, enabling remote operation through optical windows of vacuum chambers, cryostats, or chemically aggressive environments.

A particularly direct optical observable of a periodic magnetic domain pattern is the diffraction it imprints on a probe beam. The radial position of the diffraction maximum encodes the average domain periodicity, while the angular intensity distribution carries information about the symmetry of the domain pattern. Magneto-optical diffraction from multi-domain garnet films is well known from Faraday-effect sensors, in which the distribution of light among the diffraction orders follows the net magnetization of the film. This has been exploited by detecting the intensity, yielding a signal quadratic in the net magnetization [22-24], or by confocal optics collecting the diffracted light in compact magnetic-field sensors and optical current transformers [25]. The magneto-optical contribution to diffracted beams has been quantitatively characterized in Bi-substituted iron-garnet gratings [26]. Time-resolved diffraction has been used to probe nanoscale domain-wall dynamics [27]. The reciprocal-space character of the diffraction is shared with lensless magnetic imaging techniques such as diffractive imaging [28] and X-ray vector nanotomography [29]. In all of these sensor implementations, however, the diffraction enters the signal only through its intensity, while the geometry of the diffraction pattern, i.e., the angular position of the diffraction pattern set by the domain period and its azimuthal distribution set by the domain orientation, has not been used as a sensing observable.

A readout based on the geometry of the diffraction pattern offers distinct advantages over real-space approaches. The far-field propagation of light performs the Fourier transformation of the domain pattern physically, the information contained in the domain texture is encoded into a small number of parameters of the diffraction ring obtained from a single camera frame, and since the ring averages over a large number of domain periods, the stochastic labyrinth configuration is converted into a well-defined mean domain spacing. Moreover, the radius and the azimuthal distribution of the ring do not depend on the light intensity, so that the readout is self-referenced against fluctuations of the laser power, the optical absorption, or the detector gain, which have to be compensated in intensity-based magneto-optical sensors by polarimetric or modulation techniques [14]. The CoFeB/MgO multilayer family is established as a perpendicular-anisotropy platform that hosts room-temperature chiral skyrmions and labyrinth domain phases [30-33], sensitive to applied field and temperature via the magnetic energy landscape [34-36]. The well-controlled labyrinth phase in such metallic films thus offers an attractive sensing element combining a periodic real-space pattern with a clean reciprocal-space readout via diffraction. The Ta/CoFeB/MgO stack is selected here as an ideal material system for its low coercivity and its field response in the µT range, which set the detection parameters of the present sensor. The diffraction readout itself, however, is a universal approach and is not restricted to this particular choice.

In this work, we present a proof-of-concept magneto-optical diffraction-based magnetic-field and temperature sensor using a Ta/CoFeB/MgO multilayer film with a labyrinth domain ground state. The radius and the azimuthal distribution of the diffraction ring serve directly as the sensing observables. The radial position of the diffraction maximum yields the magnitude of the out-of-plane field with quasi-linear sensitivity of order one pixel per µT, and the temperature with a resolution better than 0.1 °C from the diffraction radius at zero field. The addition of an in-plane field component is encoded in both the radial position and the azimuthal anisotropy of the diffraction pattern, enabling two-dimensional field sensing within a single sensing element. The achieved detectivity at room temperature, of the order of 30 $nT/\sqrt{Hz}$ at 1 Hz, is obtained with off-the-shelf, non-optimized components and constitutes a conservative upper-bound estimate. Unlike conventional electronic magnetometers, the method provides complete galvanic isolation between the sensing element and the readout. The sensing element contains no active electronics and can therefore operate in environments where conventional magnetic sensors are difficult or impossible to deploy, including high-voltage systems, vacuum chambers, cryogenic environments, and regions with strong electromagnetic interference.

# 2. Experimental Details

## *2.1. Measurement Setup*

### *2.1.1. Optical Setup*

The magneto-optical diffraction setup is shown schematically in Figure 1 and operates in a near-normal-incidence reflection geometry. The illumination and detection beam paths are separated by approximately 10°, analogous to configurations commonly employed in polar magneto-optical geometry, where near-normal incidence maximizes the magneto-optical Kerr effect signal [20, 21]. However, the incidence can be reduced without a significant effect on the results, and the measurement can be conducted even at normal incidence, similar to the microscope geometry.

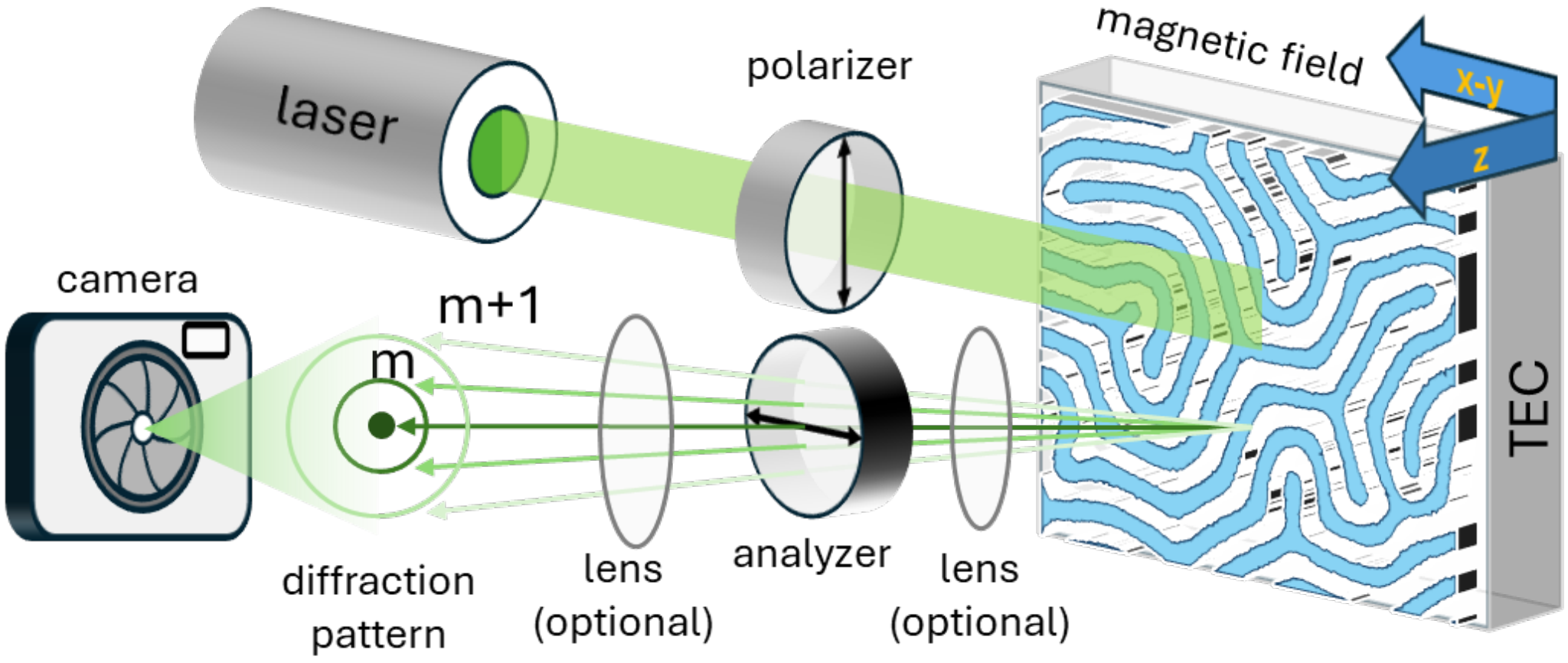

**Figure 1.** Schematic of the magneto-optical diffraction measurement setup. Collimation and magnification lenses are optional.

A laser module (Thorlabs PL251, wavelength 520 nm, output power 4.5 mW) serves as the light source. The beam passes through a 1 mm diameter pinhole aperture in front of the sample, defining the illuminated spot on the sample surface. This ensures that the diffraction signal averages over a substantial area containing a statistically significant number of magnetic domains, yielding robust periodicity information. With the domain to domain spacing of approximately 19 µm (supplementary Figure S2), the spot contains about 50 periods across its diameter, while numerical simulations show that approximately 10 periods are required for a well-defined diffraction ring (see Supplementary Information). The illuminated area can be reduced by focusing optics if laterally resolved measurements of domain periodicity variations are desired. For the present material system, the spot can thus be reduced to approximately 0.2 mm, which sets the lateral resolution of the field measurement. The beam is linearly polarized by passing through a thin-film polarizer with a high extinction ratio at the operating wavelength. The reflected light is collected by a lens positioned approximately 5 cm from the sample surface. We emphasize that the use of collimation lenses in the setup is optional and not fundamental to the method. The diffraction pattern can, in principle, be collected by a bare sensor without intermediate optics, which may allow a more compact and scalable setup. The angular spread of the diffraction maxima is governed solely by the domain periodicity through the diffraction condition, and the lenses serve only to match the angular distribution to the physical dimensions of the detector.

The collected light passes through an analyzer positioned in a cross-polarized state to the polarizer. The quantity of interest is the periodicity of the domain structure, encoded in the radius of the diffraction ring, which is expected to be symmetric with respect to field reversal. Therefore, to obtain a diffraction pattern with both magnetic field polarities, the polarizer-analyzer setting is at a crossed position.

A custom beam stop blocks the zeroth-order diffraction reflection, containing the most intensity, to prevent camera oversaturation. The diffraction pattern is recorded by a Thorlabs Zelux 1.6 MP monochrome CMOS camera (pixel size 3.45 µm, optical format 1/2.9", 10-bit ADC resolution, dynamic range up to 69 dB). Standard acquisition parameters are set to 200 ms exposure time and 30 dB gain, providing a maximum frame rate of approximately 5 Hz. For measurements requiring different contrast conditions, the exposure time and gain can be adjusted within 50 ms – 1 s and 20–40 dB, respectively. The detailed procedure for extracting the diffraction maximum position from the recorded images, including radial averaging and the Welch power spectral density estimation used for noise characterization, is provided in the Supplementary Information.

The complete optical path is placed in a closed box to prevent cross-illumination from parasitic light sources.

### *2.1.2. Magnetic Field and Temperature Control*

Two independent magnetic field sources are available. The out-of-plane (OOP) field is generated by an electromagnetic air coil that operates without a ferromagnetic core and is supplied by a Keithley 2461 stabilized current source. The coreless design eliminates magnetic remanence, which is critical for reliable operation at field values in the µT range. Fields up to 5 mT are accessible with sub-µT precision. The field amplitude is calibrated with a Hall-effect gaussmeter (F. W. Bell, model 6010) at the sample position. The coil has an inner diameter of 3 cm and a length of 6 cm, and the sample (approximately $6 \times 4$ $mm^2$) is placed at the end face of the coil, where the calculated relative field non-uniformity across the illuminated spot is below $10^{-4}$. The in-plane (IP) field is generated by a pair of coaxial coils arranged symmetrically around the sample position and driven by a Kepco current source. This configuration delivers fields up to 20 mT without the use of an iron core to avoid any remanent magnetization and magnetic field cross-talk in different directions.

The sample temperature is set by a Peltier module TEC1-071080 powered by a B&K Precision 1786B stabilized DC supply. A thermocouple mounted adjacent to the sample provides temperature readout via a digital Keithley 2000 multimeter. The viable temperature range is 25–50 °C. Above 50 °C, the power supply reaches its current limit.

The setup is intentionally constructed from standard, commercially available components without any specific noise optimization to establish a conservative baseline for the method's performance. The CMOS camera sensor is not actively cooled, the laser module has no temperature stabilization, and no anti-vibration measures are employed. The reported detectivity therefore represents a conservative (upper-bound) estimate. Since the readout is close to the photon shot-noise limit (Section 3.4), improvements are expected mainly from a higher detected light intensity.

The diffraction maximum position was found to be reproducible within 1-2 px across at least four repeated measurements under identical conditions at each parameter combination of temperature and magnetic field. This establishes the baseline measurement precision for the sensitivity and detectivity analysis presented in the Results section. Repeated measurements over a period of one month reproduce the diffraction maximum position within a few pixels. Given the temperature sensitivity exceeding 10 px/°C (see Section 3.3), this long-term reproducibility is limited mainly by setting the sample holder to an identical temperature within 0.1 °C, while the stochastic domain configuration contributes less than 0.5 px (Supplementary Information).

## *2.2. Samples and Materials*

The sensing method demonstrated in this work relies on magneto-optical diffraction from a labyrinth-like magnetic domain structure. We employ a ferromagnetic multilayer stack of composition $Ta(5)/Co_{20}Fe_{60}B_{20}(1.0)/Ta(0.08)/MgO(2)/Ta(5)$ (thicknesses in nanometers), deposited on a high-resistivity Si(100) substrate with native oxide. The films were grown by DC magnetron sputtering at a base pressure better than $1 \times 10^{-8}$ mbar using argon as the sputtering gas at a working pressure of $5 \times 10^{-3}$ mbar. No annealing was applied after deposition. The sample was characterized by magneto-optical hysteresis loop measurements over the full investigated temperature range of 25–50 °C (Figure S1). The measurements confirm perpendicular magnetic anisotropy (PMA) with vanishing remanence at all temperatures. The saturation field lies in the range of hundreds of µT, comparable to stacks used in magnetic tunnel junction (MTJ) and spin-orbit torque (SOT) based field sensors that exploit multi-domain states and magneto-resistive readout [9, 12, 37]. With increasing temperature, the effective magnetic anisotropy decreases, as evidenced by the progressive tilt of the hysteresis loops, in line with the temperature reduction of interfacial PMA documented in CoFeB/MgO with related heavy-metal underlayers [38]. The sample exhibits a spin-reorientation transition temperature at which the magnetic easy axis rotates from perpendicular to in-plane. However, this transition lies above the accessible temperature range with the present setup.

The zero-field domain structure was imaged by Kerr microscopy (Figure S2), revealing a labyrinth domain pattern with no preferential orientation. The isotropic character of this domain state is a prerequisite for the circular symmetry observed in the diffraction patterns in this study. However, preferential elongation or types of translational ordering will also be accessible by the measurement method, as they change the diffraction pattern. The characteristic domain spacing was extracted from the Kerr images by measuring the average distance between adjacent domain walls. This value provides the real-space calibration for the diffraction measurements. For the optical configuration employed here, the diffraction radius of 250 px in the diffraction pattern corresponds to a characteristic domain spacing of approximately 18 µm. A two-dimensional Fourier analysis of the Kerr image yields a domain spacing of approximately 19 µm, in reasonable agreement with this calibration. Since this conversion applied to all results, we restrict ourselves to evaluating the diffraction pattern in pixels.

We stress that the multi-domain labyrinth state is not unique to the specific material and stack composition used here. It can be achieved across a range of magnetic layer thicknesses, material compositions, and capping configurations [32, 34]. The operational parameters of the sensor, e.g., field range, temperature range, and sensitivity, are therefore tuneable through materials engineering. The present work focuses on demonstrating and quantifying the magneto-optical diffraction sensing method as a proof of concept using a single representative material composition.

Compared with Bi-substituted iron garnets, which are commonly used in magneto-optical sensors [14, 25] and provide a large Faraday rotation, the metallic ultrathin film gives a considerably weaker magneto-optical signal, but it is deposited by room-temperature sputtering on standard Si substrates. The temperature dependence of its interfacial anisotropy provides the temperature readout, at the cost of the required decoupling of the field and temperature responses (Section 3.3). The material trade-offs and the long-term stability are discussed in Supplementary Information.

## 3. Results and Discussion

### *3.1. Magneto-Optical Diffraction Pattern*

To prove that the detected signal originates from magneto-optical diffraction by the periodic domain structure, rather than from surface scattering, interference, or other optical effects, we acquired two control measurements. First, when the sample magnetization is driven to saturation by a sufficiently large out-of-plane field, the multi-domain state is eliminated, and no diffraction ring is observed on the camera, only the background signal remains. Second, replacing the magnetic sample with a non-magnetic mirror under otherwise identical optical conditions also produces no diffraction pattern. These measurements prove unambiguously that the bright intensity ring arises from the spatial modulation of the magneto-optical Kerr effect across the labyrinth domain structure [26, 27].

Under the standard near-crossed polarizer–analyzer configuration at zero external magnetic field with a zeroth-order beam stop, the diffraction pattern appears as an intensity ring whose radius corresponds to the reciprocal value of the average domain periodicity, similarly to X-ray techniques [39-41]. The circular symmetry of the ring was quantitatively verified by fitting an ellipse to the ring contour. The ring is circular within 1% of the diffraction radius, confirming the isotropic distribution of domain orientations in the labyrinth state. The detailed evaluation procedure, including the radial profile binning and curve-fitting methodology, is described in the Supplementary Information.

Under certain field and temperature conditions, an additional diffraction ring appears at a larger radius, corresponding to a higher diffraction order, as the effect is governed by the diffraction equation. While observing multiple orders provides further confirmation of the magneto-optical nature of the signal, the analysis presented here is restricted to a single diffraction order, and the optical geometry is set accordingly. The absolute diffraction order of the evaluated ring is not determined. However, this does not affect the proof-of-concept demonstration, as the sensing principle relies on tracking changes in the ring position rather than on absolute knowledge of the diffraction order.

The position of the ring is set by the diffraction condition, i.e., by the wavelength, angle of incidence and the domain spacing only. The layer stack geometry and the substrate influence the intensity of the ring through the reflectance and the Kerr signal but not its position. The substrate thickness plays no role since the Si substrate is opaque at 520 nm.

## 3.2. *Out-of-Plane Field Operation*

Figure 2a–c shows a series of diffraction patterns recorded at constant temperature with varying out-of-plane magnetic field. With increasing field magnitude, two systematic changes are observed. First, the diffraction ring contracts toward a smaller radius, indicating an increase in the characteristic domain correlation length. This is consistent with the well-established behavior of labyrinth domain states in PMA thin films, where an applied perpendicular field expands the domains aligned with the field at the expense of antiparallel domains, increasing the effective repeat distance [34]. Second, the angular width of the diffraction ring increases, reflecting a growing distribution of domain correlation length as the system approaches the transition to a uniformly magnetized state.

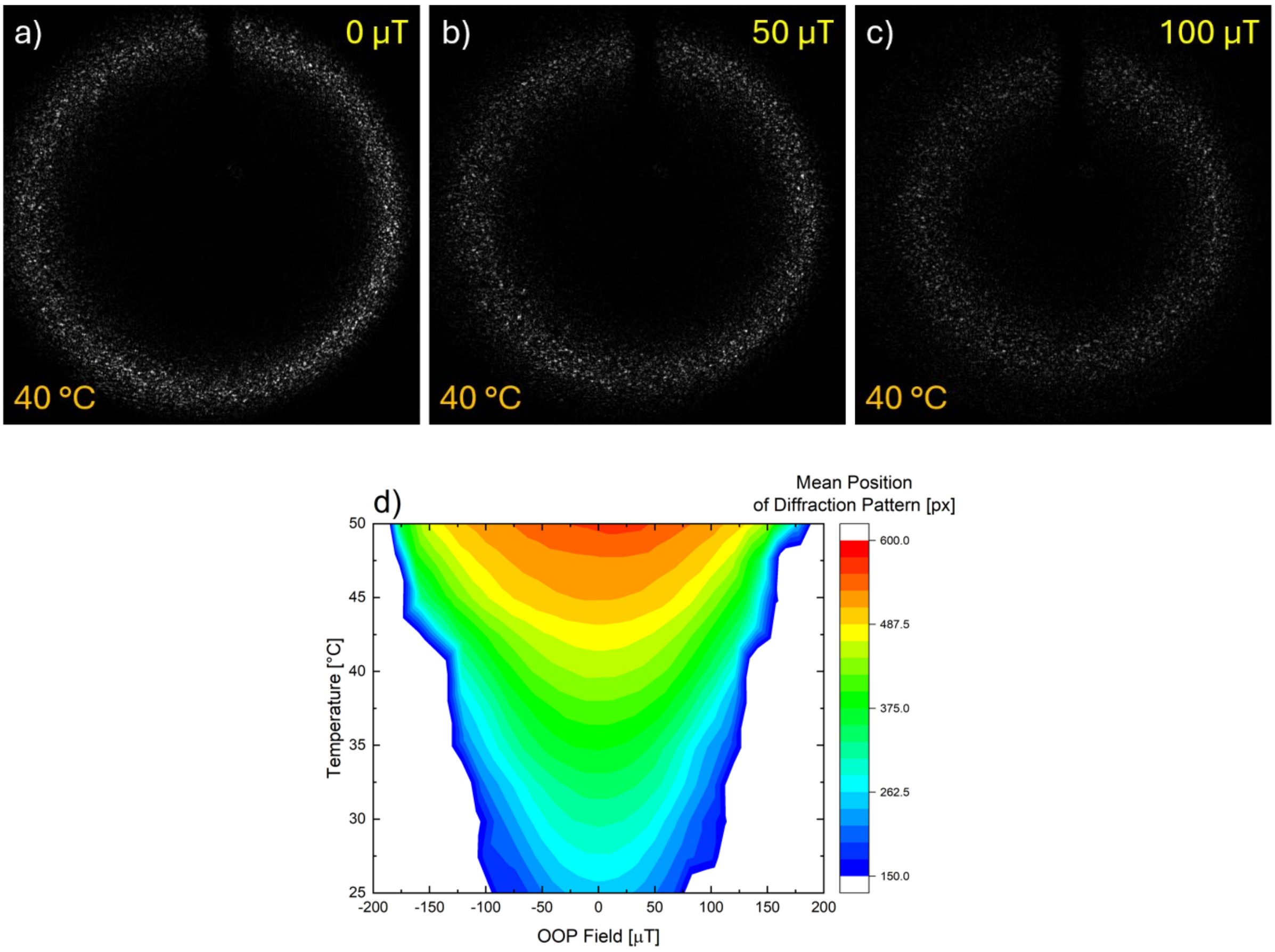

**Figure 2 a-c)** Series of diffraction patterns at constant temperature dependent on magnetic field in the out-of-plane direction. d) contour map of the diffraction maximum position in dependence on magnetic field and temperature.

The ring contracts smoothly and continuously as the field increases until it recedes behind the beam stopper. Beyond this point, no diffraction signal is detected, consistent with the sample reaching magnetic saturation, as confirmed independently by hysteresis loops (Figure S1). The dependence is symmetric with respect to field polarity: identical ring radii are observed for fields of equal magnitude but opposite sign. The ring radius shows no hysteresis between increasing and decreasing field sweeps within the precision of 1 px, and after saturation of the film the ring radius is reproduced within 1–2 px.

At a fixed magnetic field, the diffraction ring radius increases with higher temperature, corresponding to a decrease in the average domain spacing. Simultaneously, the field range over which the multi-domain state persists and hence over which a diffraction signal is measurable expands [38]. Both effects are consistent with the progressive decrease of effective magnetic anisotropy at elevated temperatures observed in the hysteresis loops (Figure S1), and with the expected approach toward the spin-reorientation transition at temperatures above the range of the present setup.

The systematic dependence of the diffraction maximum position on both field and temperature is summarized in the contour map of Figure 2d, covering field values from 0 to 200 µT in both polarities and temperatures from 25°C to 50 °C across 25 measurement points. The map reveals a continuous evolution of the ring position, with the accessible field range broadening at higher temperatures. Regions where no diffraction signal is detected, corresponding to magnetically saturated states, appear as blank areas, predominantly at lower temperatures and higher fields.

The position of the diffraction maximum $R$ as a function of out-of-plane magnetic field $B_{OOP}$ at constant temperature follows a quadratic dependence over the full field range from zero to saturation (Figure 3a). This functional form is analogous to the field response observed in TMR-based sensors operating with magnetic domain states, where the magnetoresistance varies quadratically near zero bias field [9, 37]. Two complementary sensitivity metrics are extracted, quadratic coefficient $a$ and linear slope $d$.

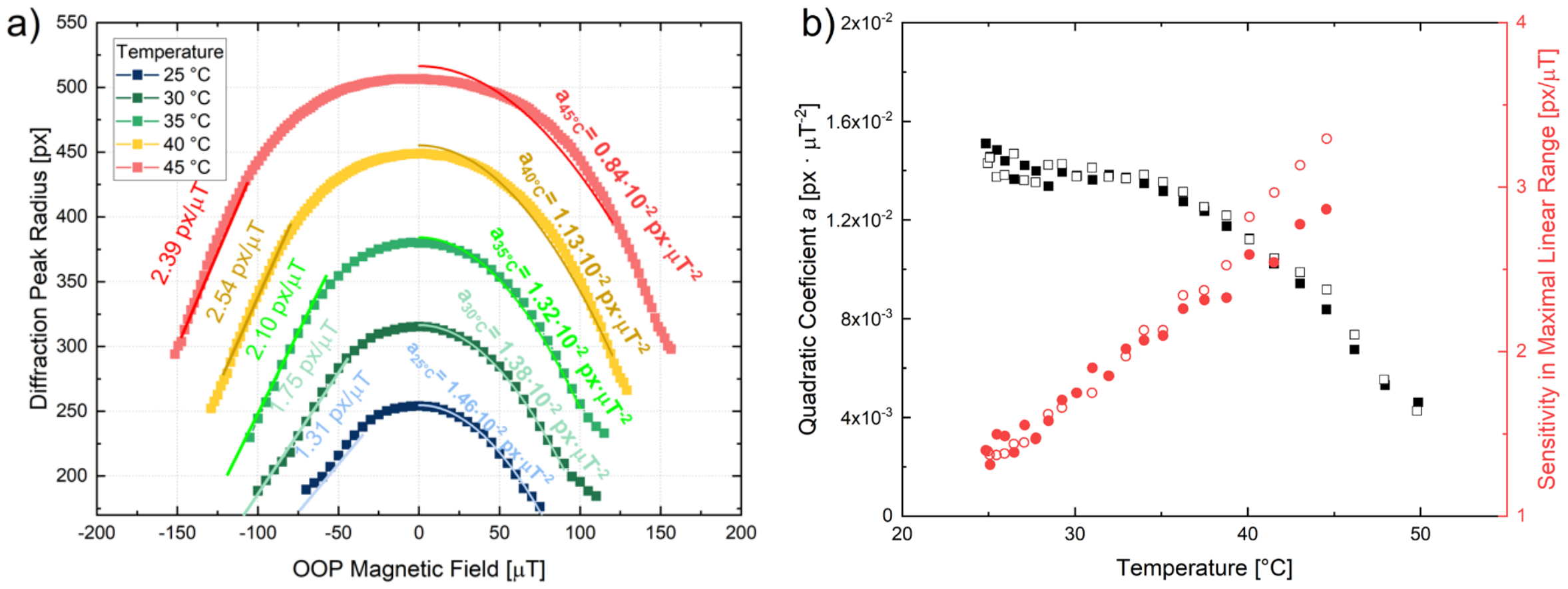

**Figure 3.** Positions of diffraction peak maximum in dependence on temperature and OOP field. a) Visualization of sensitivity in the quasi-linear regime and the evaluation of the position-field proportionality coefficient in the quadratic dependence at selected temperatures. b) Quadratic sensitivity coefficient and linear sensitivity coefficient in dependence on temperature.

The coefficient $a$ is obtained from a parabolic fit $R(B) = R(0) - aB^2$ over the entire accessible field range. It characterizes the overall curvature of the response and determines the field resolution near zero field, where the slope of $R(B)$ vanishes. Given the measurement precision of 1 px established in Section 2, the minimum resolvable field change near zero field is estimated as $\Delta B_{min} = \sqrt{\frac{1}{a}}$ , yielding approximately 8.5 µT. In practice, the low resolution around zero field is avoided by operating the sensor in the quasi-linear regime with a constant bias field, similarly to magnetoresistive sensors with a symmetric, quadratic field response [37]. The temperature dependence of $a$ is shown in Figure 3b and remains approximately constant from 25 °C to ~35 °C and then decreases at higher temperatures.

At higher fields, the $R(B)$ curve has an approximately linear region with near constant slope. To objectively characterize this regime, a sliding fitting window is applied across the data, and the widest range for which a linear fit achieves an adjusted $R^2 > 0.995$ is selected. The resulting slope is of the order of 1 px/µT, meaning that field changes of approximately 1 µT are resolvable in this regime. The linear slope increases monotonically with temperature over the full investigated range (Figure 3b), reflecting the broader and steeper quasi-linear section available at higher temperatures, where the expanded field range produces more extended linear behavior.

The divergent temperature dependences of $a$ (approximately constant, then decreasing) and the linear slope (monotonically increasing) reflect the changing shape of the $R(B)$ curve. At elevated temperatures, the wider accessible field range stretches the parabola, producing a more extended quasi-linear region with a higher local slope but reduced overall curvature.

### *3.3. Decoupling Field and Temperature*

A key observation from the contour map in Figure 2 is that the absolute position of the diffraction maximum does not uniquely relate to the magnetic field. The same ring radius may arise from different combinations of field and temperature. For instance, a moderate field at low temperature can produce the same diffraction radius as a stronger field at a higher temperature. This ambiguity must be addressed for the method to be applicable as a sensor.

At zero applied field, the diffraction maximum position is a function of temperature alone, as the equilibrium domain periodicity is governed by the temperature-dependent magnetic anisotropy. Magneto-optical techniques have been similarly employed as quantitative thermometers in magnetic films [14, 15]. Figure 4 shows this dependence, which is linear over the entire investigated temperature range with a slope exceeding 10 px/°C and a coefficient of determination $R^2 = 0.999$. At the established precision of 1 px, this corresponds to a temperature resolution better than 0.1 °C. The measurement requires a single diffraction pattern acquisition at zero field and comparison with a pre-recorded calibration curve, thereby making the temperature determination rapid and operationally simple. We note that the zero-field position also varies with the applied out-of-plane field due to the general $R(B_{OOP}, T)$ dependence. However, the slope of R vs. T at a finite field remains linear, only offset. Therefore, the temperature determination can also be performed at a known bias field if zero-field conditions cannot be achieved.

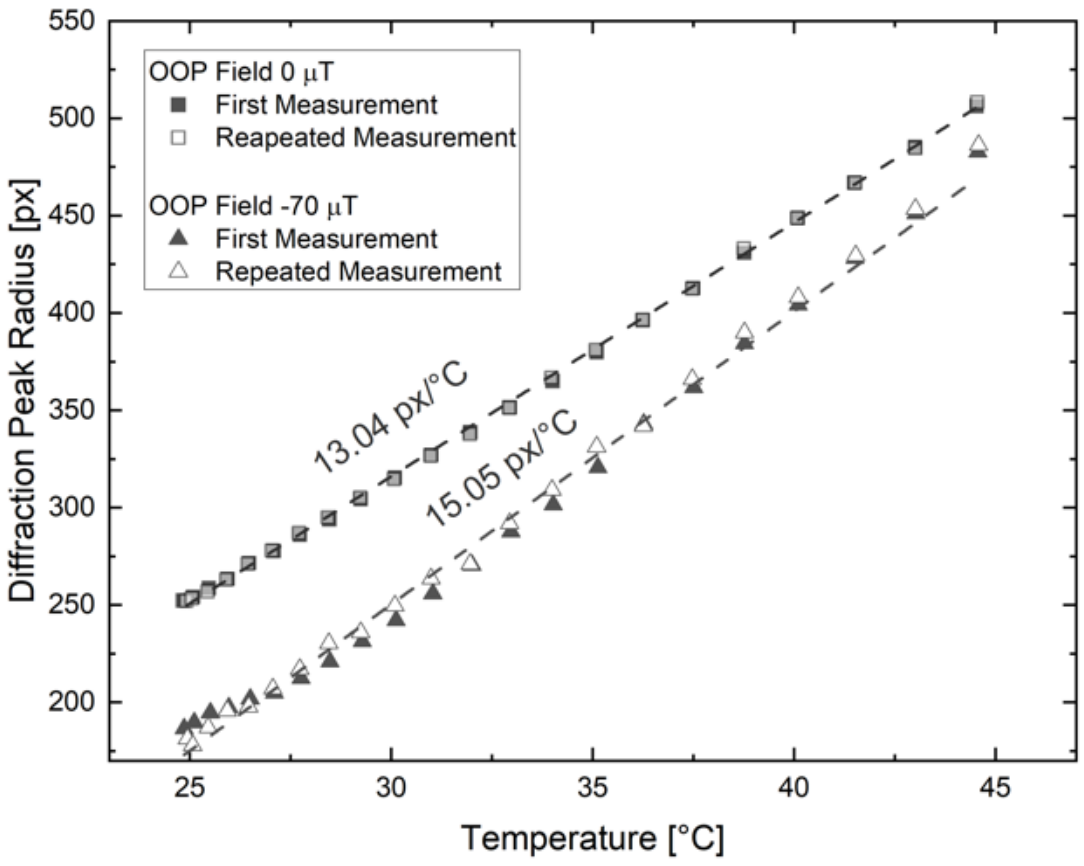

**Figure 4.** Radius of diffraction maximum ring at selected fields in dependence on temperature. This effectively represents the temperature sensitivity.

With the temperature known, the magnetic field is extracted from the relative change of the diffraction maximum position, defined as

$$\frac{\Delta R}{R(0)} = \frac{\left(R(B) - R(0)\right)}{R(0)}$$

Figure 5a shows this quantity as a function of applied magnetic field at various temperatures. The relative representation removes the temperature-dependent offset in the absolute radius and yields a clean quadratic dependence $\Delta R/R(0) = -\alpha \cdot B^2$. The coefficient $\alpha$ is distinct from the absolute quadratic coefficient $a$ and captures the normalized field sensitivity.

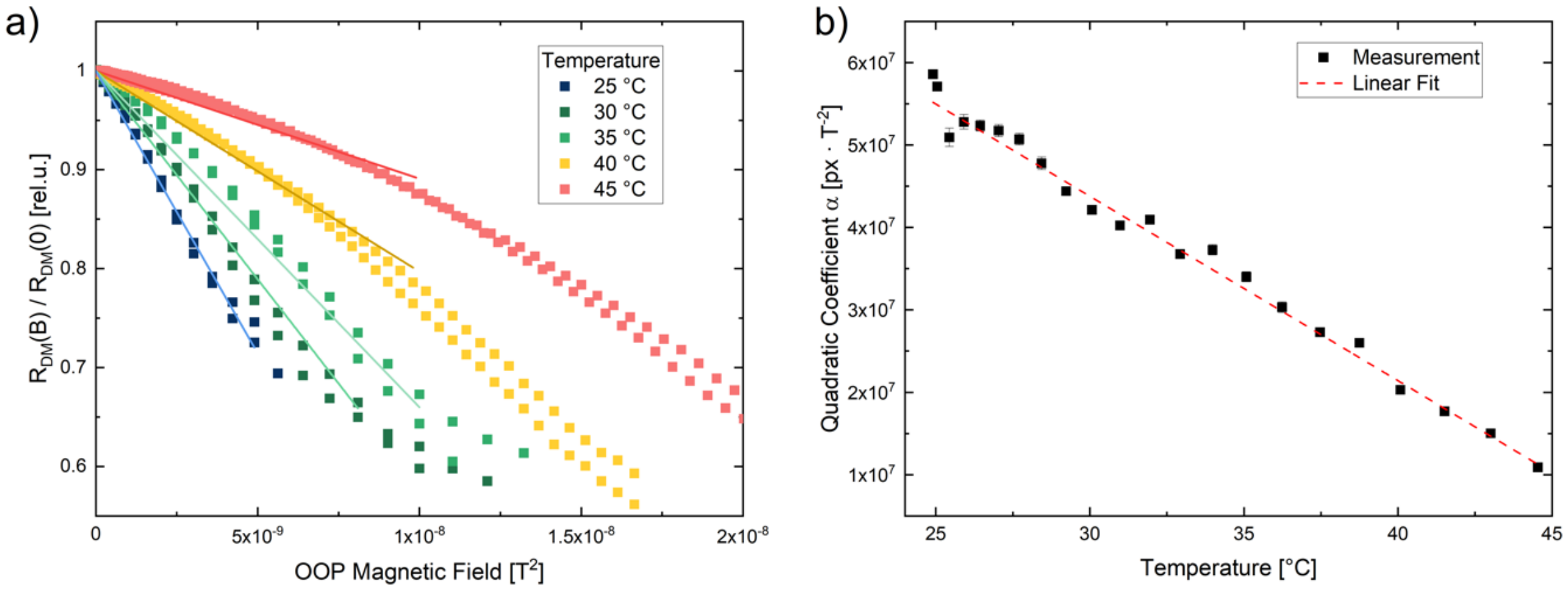

**Figure 5**. a) Relative change of the diffraction position maxima in dependence on field. b) Temperature dependence of the relative proportionality coefficient α.

The crucial result is shown in Figure 5b: $\alpha$ depends linearly on temperature. This linear relationship provides a straightforward calibration path. Once the temperature is determined from the absolute value of the diffraction pattern radius, the corresponding $\alpha$ is deduced from the calibration curve, and the measured relative change uniquely determines the magnetic field. The linearity of $\alpha(T)$ ensures that interpolation between calibration points is reliable without higher-order corrections.

This two-step protocol, with zero-field measurement of temperature and subsequent relative change in field, decouples the two sensitivities and enables the magneto-optical diffraction approach to serve as both a temperature and magnetic field sensor within a single measurement platform.

The accuracy of this protocol was tested by a leave-one-out cross-validation of the 22 field sweeps between 25 and 45 °C, in which the calibration curves were determined without the sweep to be reconstructed (see Supplementary Information, Figure S10). With the calibration functions used above, the temperature is reproduced with an RMS error of 0.15 °C and the field with an RMS error of 4.9 µT, which improves to 0.06 °C and 3.8 µT with higher-order calibration functions. These values characterize the calibration accuracy, which is distinct from the resolution given by the noise. Without the temperature correction, a temperature change of 1 °C would appear as an apparent field change of 7–19 µT, depending on the bias field, which shows that the decoupling is indispensable for field measurements at the µT level.

## *3.4. Detectivity and Noise Characteristics*

The noise-limited field resolution of the presented method was evaluated by recording 1000 consecutive diffraction pattern images at zero applied field using the standard acquisition parameters (200 ms exposure, 30 dB gain) at room temperature. At approximately 5 Hz, this sequence takes 200 seconds and provides a representative sampling of temporal fluctuations in the diffraction maximum position. The evaluated maximum position across these sequences remains stable within 1 px (Figure S3), consistent with the reproducibility baseline established previously. For the noise series, the ring centre and the fitting window were kept fixed for the whole series, which avoids the additional evaluation noise of a fitting window re-centred in each frame.

The noise spectral density of the maximum position was computed using Welch power spectral density (PSD) estimation [42] (methodology details in the Supplementary Information). The detectivity, defined as the minimum resolvable field-induced change per unit bandwidth, was obtained by combining the PSD at 1 Hz with the linear sensitivity from the quasi-linear regime [43]. We report detectivity at 1 Hz, as the maximum measurement frequency of 5 Hz (limited by the camera exposure time) does not permit reliable evaluation at the commonly reported 10 Hz benchmark. Reduction of the exposure time to achieve higher frame rates was tested but resulted in insufficient diffraction contrast for reliable peak position evaluation. We note here that this is only a limitation of the camera used and can be solved by using specialized camera equipment.

Figure 6a shows the detectivity spectra of six independent series recorded at room temperature with 200 ms exposure, and Figure 6b the detectivity at 1 Hz of series recorded with exposure times of 50–500 ms and camera gains of 30 and 40 dB. At 100–200 ms exposure, the detectivity is 31 ± 3 nT/√Hz. The Allan deviation reaches 20–35 nT at averaging times of a few seconds, above which the drift of the setup dominates. The per-frame scatter of the ring position decreases with the exposure time approximately as $\frac{1}{\sqrt{t}}$ and lies within a factor of two of the photon shot-noise limit given by the approximately $1.3 \times 10^6$ photoelectrons detected in the ring per frame. Moreover, the total intensity of the diffraction pattern fluctuates by 2.4 % RMS, including step-like jumps of the laser intensity of 3–5 %, while the ring position is uncorrelated with the intensity, which directly demonstrates that the geometric readout is self-referenced against intensity fluctuations. Since the same ring radius serves as the thermometer, the position noise corresponds to a temperature-equivalent noise of $3.9 \pm 0.4$ mK/$\sqrt{}$Hz at 1 Hz, which represents an upper bound, since the sample temperature was not stabilized during these series.

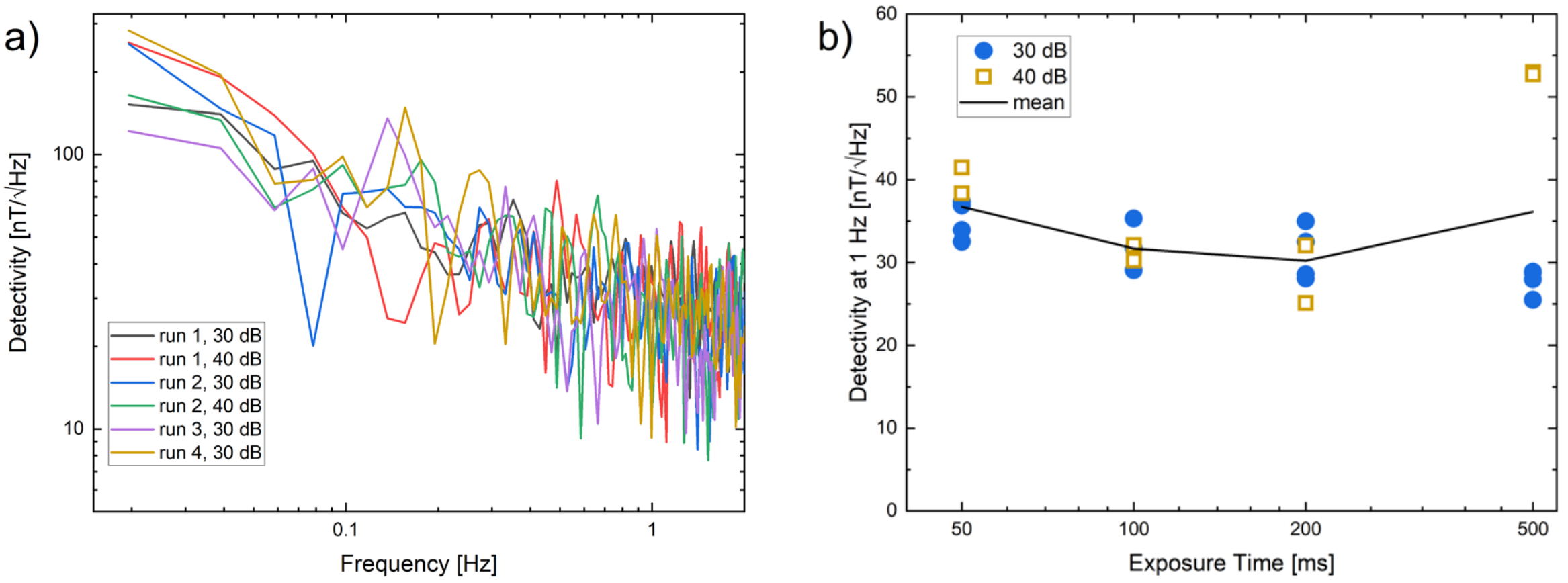

**Figure 6**. Noise characteristics at room temperature. a) Detectivity spectra (amplitude spectral density of the ring position converted to field) of six independent series with 200 ms exposure at two distinct camera gain settings. b) Detectivity at 1 Hz of all series in dependence on the exposure time for camera gains of 30 and 40 dB, the line connects the mean values.

We stress that the present value constitutes a conservative upper-bound estimate, obtained with an uncooled camera, a non-stabilized laser source, and no vibration isolation. Since the readout is close to the shot-noise limit, the detectivity can be improved mainly by increasing the detected light, e.g., by a higher laser power, a higher magneto-optical contrast, or a longer integration, with the noise decreasing approximately with the square root of the detected photon number. The position noise was recorded at zero field and at 20 µT with the same outcome, while the sensitivity was taken from the quasi-linear regime.

### 3.5. *In-Plane Field Operation*

Since the diffraction pattern is part of a 2D Fourier transform of the real space domain distribution, which changes significantly depending on the magnetic field direction, the vectorial nature of the proposed experimental approach can be utilized. An applied in-plane field acts on the diffraction pattern through two independent observables: the radial position of the diffraction maximum, which encodes the domain lateral separation, and the azimuthal intensity distribution, which encodes the orientation of the elongated domains [39, 41]. The domains elongate along the direction of the applied in-plane field, and the diffraction pattern is correspondingly elongated in the perpendicular direction [44]. The change of the average domain separation, encoded in the radial position of the diffraction maximum, is not a manifestation of a remanent out-of-plane component of the in-plane field. Rather, it reflects the reduction of the effective uniaxial anisotropy energy when the magnetization within the domains is canted away from the easy axis by the in-plane field. The lower effective anisotropy reduces the energy cost of the domain walls and energetically favours a state with a smaller domain period, in agreement with the increase of the ring radius [34, 44].

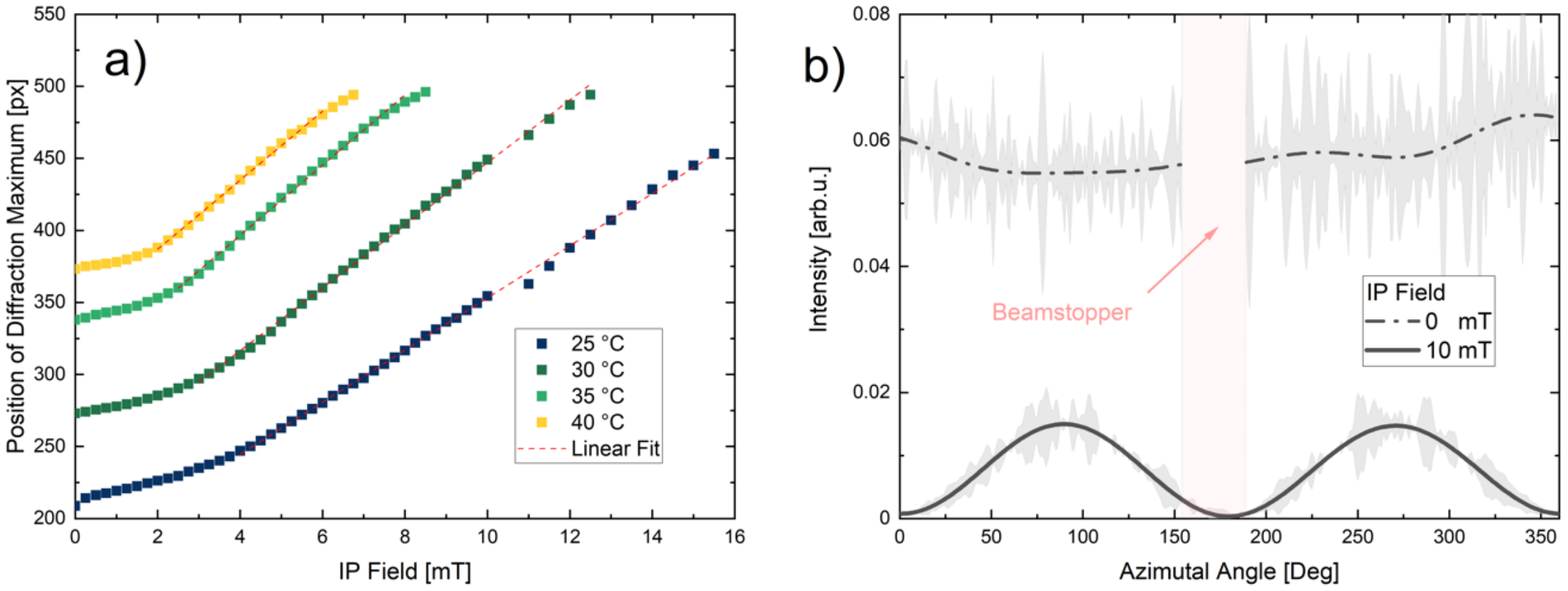

**Figure 7**. a) Position of diffraction peak maximum at various temperatures in dependence on magnetic field in-plane direction. b) Azimuthal dependence of intensity on in-plane magnetic field. At zero field, no preferential direction is visible. At 10 mT, two peaks with 180° separation appear, indicating a twofold symmetry of the diffraction pattern, which is further calculated using angular autocorrelation of intensity.

A parasitic out-of-plane field component of the in-plane magnet, caused by a small tilt of its axis, was subtracted prior to the analysis (see Supplementary Information). Figure 7a shows the dependence of the diffraction maximum position on the in-plane field at several temperatures. Two regimes are apparent. At low in-plane fields the radial position changes only weakly. Above a temperature-dependent threshold, the radial position grows quasi-linearly with the in-plane field magnitude. Both the threshold and the steepness of the linear regime evolve systematically with temperature, consistent with the reduction of the effective anisotropy already indicated from the out-of-plane measurements. Complementary information is contained in the azimuthal distribution of the diffraction intensity. Figure 7b shows the azimuthal intensity profile, and Figure S9b shows the derived circular autocorrelation at 180°, evaluated according to the procedure described in the Supplementary Information (representative diffraction patterns at increasing in-plane field are shown in Figure S8). At zero in-plane field, the azimuthal profile is featureless within experimental noise, consistent with the isotropic labyrinth state. Upon application of an in-plane field, two intensity maxima separated by 180° emerge in the azimuthal profile, indicating a twofold symmetry of the diffraction pattern. The orientation of the two maxima is set by the direction of the in-plane field but does not distinguish its polarity. Under the field reversal, the domain elongation axis is unchanged, and the diffraction pattern is therefore preserved. The azimuthal analysis consequently determines the in-plane field axis only modulo 180°. Combining the radial and azimuthal observables, the diffraction pattern can serve as a two-dimensional vector-field probe at constant temperature. With no in-plane field applied, the radial position of the diffraction maximum determines the magnitude of the out-of-plane field. With an in-plane field applied, the additional radial change and the azimuthal anisotropy provide the magnitude and the axial orientation of the in-plane component. The method thus returns both the amplitude and the general direction of the applied field, except for the polarity along the in-plane axis, within the operational range set by the magnetic film.

To quantify the angular information, the twofold anisotropy $A_2$ of the azimuthal ring intensity, i.e., the amplitude of its $\cos 2\phi$ component relative to the mean intensity, and the corresponding axis were evaluated for in-plane fields at three temperatures (Figure S11). At zero in-plane field, the stochastic labyrinth exhibits a residual anisotropy of $A_2$ = 0.02–0.06 with a random axis. The field-induced anisotropy exceeds this residual value above approximately 1 mT, increases nearly linearly with a slope of 0.12–0.13 $mT^{-1}$ between 1 and 2.5 mT, and reaches approximately 0.6 at 6–8 mT, while the ring radius increases by 3–13 % at 2 mT. Above 2 mT, the anisotropy axis is fixed within ±1.3°. With the per-frame noise of $A_2$ of $1.4 \times 10^{-3}$, the statistical uncertainty of the axis is approximately 0.1° per frame at $A_2$ = 0.3, and the in-plane field resolution in the linear regime is approximately 10 µT per frame.

## 4. Conclusions

In this work, a proof-of-concept magnetic field and temperature sensor based on the geometry of the magneto-optical diffraction pattern of labyrinth domains in a Ta/CoFeB/MgO multilayer has been presented. In contrast to earlier magneto-optical sensors, in which the domain structure entered only through the measuring the intensity of magneto-optical signal, and to real-space imaging of the domain texture, the radius and the azimuthal distribution of the diffraction ring serve directly as sensing observables obtained from a single camera frame. The ring radius provides the out-of-plane field with a quasi-linear sensitivity of the order of one pixel per µT and the temperature with a resolution better than 0.1 °C, a two-step calibration decouples both quantities, and an in-plane field is detected through the radial shift and the twofold azimuthal anisotropy. The calibration reproduces the field within a few µT and the temperature within 0.1–0.2 °C, and the detectivity of about 30 $nT/\sqrt{Hz}$ at 1 Hz at room temperature, obtained with non-optimized laboratory components, is close to the photon shot-noise limit of the readout.

The main advantage of the diffraction readout lies in the combination of its properties rather than in the absolute detectivity. The sensing element is a passive thin film stack without electrical contacts, providing complete galvanic isolation, and the same element delivers the out-of-plane field, the in-plane field axis, and the temperature. Such an element can, for instance, monitor the current-induced field and the temperature of a conductor at high electric potential, or be placed inside a vacuum chamber or cryostat and read out through an optical window.

Beyond absolute performance, the magneto-optical diffraction approach offers qualitative advantages for specific applications. The method is inherently scalable: the illuminated area can be expanded to average over larger sample regions, or detector arrays can be employed for spatially resolved field mapping. Finally, the possibility of lensless operation could enable compact, integrated sensor architectures without the optical complexity of imaging-based approaches.

## Acknowledgements

This research was funded by the Czech Science Foundation (project No. 23-06691S) and the Charles University grant SVV–2026–260836.

## Competing interests

The authors declare no competing interests.

## Data availability statement

The data that support the findings of this study are available from the corresponding author upon reasonable request.

## Author Contributions

JZ and MV proposed the study and devised the methodology. JZ conducted the experiments and evaluated the data under MV's supervision. JZ and MV both prepared the manuscript.

### Generative AI disclosure

During the preparation of this work, the authors used Claude (Anthropic) to assist with language editing, readability, code for the numerical simulations and detectivity evaluation, and with organizing and cross-checking the bibliography. All scientific content, including experimental data, data analysis, and conclusions, was produced by the authors. The authors reviewed and edited all AI-assisted output, confirmed the accuracy, and take full responsibility for the content of the publication.

# Contactless Magnetic Field and Temperature Sensing by Magneto-Optical Diffraction from Labyrinth Domains

Jakub Zázvorka[1], Martin Veis[1]

[1] Charles University, Faculty of Mathematics and Physics, Institute of Physics, Ke Karlovu 5, 121 16, Praha.

## Supplementary Information

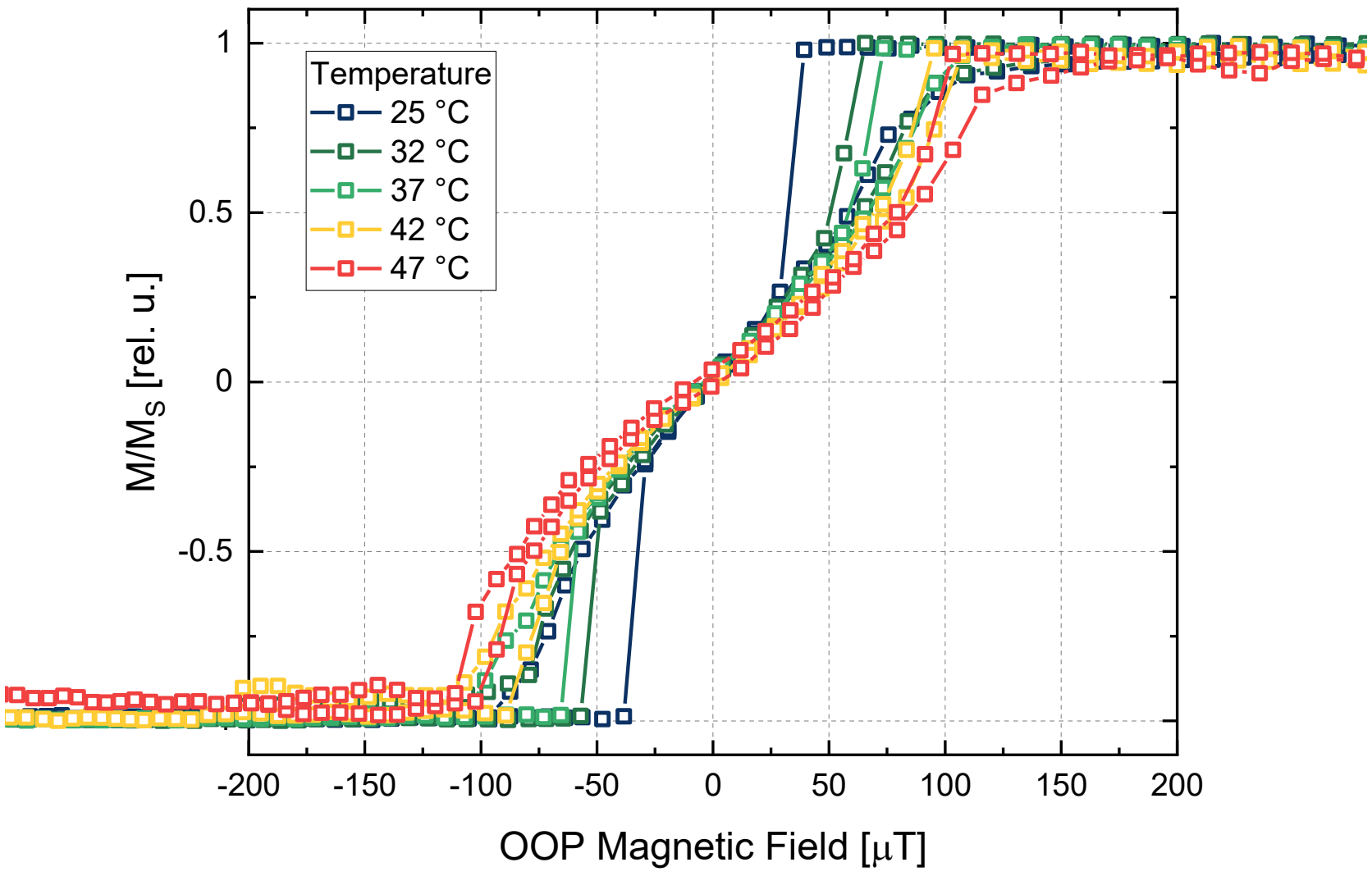

**Figure S1.** Magnetic hysteresis loops measured by magneto-optical spectroscopy in dependence on temperature.

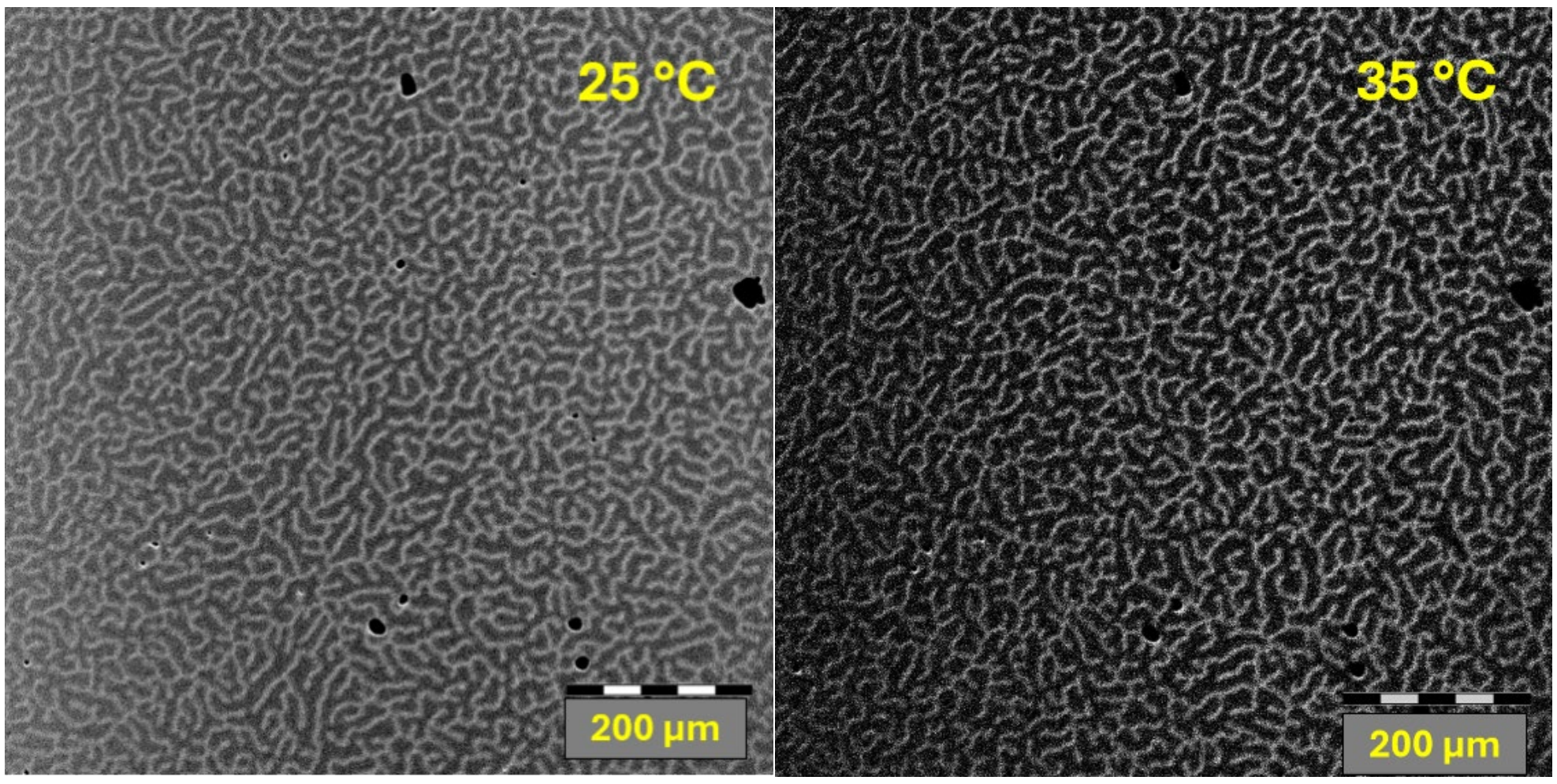

**Figure S2.** Magneto-optical Kerr microscopy images of the multi-domain state at zero field at two distinct temperatures.

# Sup1. Diffraction evaluation procedure

## Sup1.1. Data Acquisition and Preprocessing

The diffraction patterns are recorded by the CMOS camera as intensity matrices with 10-bit resolution. The raw data are stored as plain-text files to preserve the full dynamic range without compression artifacts, although other image formats are equally compatible with the evaluation pipeline. For each measurement series at a given temperature, a background image is acquired in a magnetic field sufficient to saturate the sample magnetization, in the absence of magnetic domains. This background image captures the optical baseline of the setup, including stray light and camera dark current. The background is subtracted from each diffraction pattern prior to analysis. While the diffraction signal is observable without background subtraction, the procedure improves the contrast and the reliability of the subsequent peak fitting. A separate background image is recorded for each temperature and measurement cycle to account for any drift in the optical alignment or camera response.

The evaluation of the diffraction ring requires knowledge of its geometric center, from which all radial distances are measured. The center position is determined in a two-step process. First, an initial estimate is set manually based on visual inspection of the diffraction pattern. Second, the center is automatically refined via a grid search that minimizes the azimuthal variance of the intensity sampled along a circular annulus at the estimated ring radius. A low azimuthal variance indicates a well-centered annulus, as any offset from the true center introduces a systematic angular modulation of the sampled intensity. The refined center is fixed across all images in a measurement batch, since the camera position remains unchanged throughout the measurement series.

To verify the circular symmetry of the diffraction ring, an ellipse is fitted to the ring contour using a RANSAC (Random Sample Consensus) robust fitting algorithm [1]. Ring points are collected by sampling the intensity along radial lines from the center at 360 angles and identifying the local maximum within a search window around the estimated radius. An optional angular wedge can be excluded to avoid the shadow region of the beam stop. The fitted ellipse parameters yield an eccentricity score. For all measurement conditions reported in the main text, the diffraction ring was found to be circular within 1% of the ring radius, confirming the isotropic character of the labyrinth domain state. In cases where significant ellipticity is detected, the code applies a de-elliptization transformation (an affine rescaling anchored at the center) to map the image to a circular geometry prior to further analysis. This correction was not required for the data presented in this work.

## Sup1.2. Radial Profile and Diffraction Maximum Position

The position of the diffraction maximum, the primary observable used for sensing, is extracted from the angle-averaged radial intensity profile. The radial profile $I(r)$ is computed by binning all pixels of the background-subtracted image according to their integer distance $r$ (in pixels) from the determined center and averaging the intensity within each radial bin. This azimuthal averaging yields a one-dimensional profile that captures the mean radial distribution of the diffracted intensity.

The peak position is determined through the following two-stage procedure:

(i) Coarse peak localization. A smoothed version of the radial profile is computed using a one-dimensional Gaussian filter ($\sigma = 5$ px) for the sole purpose of approximately locating the maximum. The search range is restricted to radii between 50 px (determined by the beam-stop shadow) and 600 px (determined by the image dimensions). This smoothed profile is not used for any quantitative fitting.

(ii) Gaussian fitting. A Gaussian function of the form

$$I(r) = A \cdot \exp\left[-\frac{(r-\mu)^2}{2\,\sigma^2}\right] + C_0$$

is fitted to the unsmoothed radial profile within a symmetric window, centered on the coarse peak position identified in step (i) [2]. Here, $A$ is the amplitude, $\mu$ the peak center (diffraction maximum position), $\sigma$ the peak width, and $C_0$ a constant baseline offset. The fitted peak center $\mu$, reported in units of pixels, is the quantity used throughout the main text as the diffraction maximum position.

As an independent cross-check, the background-subtracted image is additionally smoothed with a two-dimensional Gaussian filter and binarized using an intensity threshold. The largest connected component of the resulting binary mask is identified, and the mean and median radial distances of the masked pixels from the center are computed. These values are consistent with the Gaussian fit center $\mu$ and serve to verify the robustness of the peak determination. The results reported in the main text are based exclusively on the Gaussian fit center $\mu$. However, the overall field and temperature dependences are reproduced by the mask-based measures, differing only by a small systematic offset.

### Sup1.3. Azimuthal Intensity Distribution and Symmetry Analysis

To characterize the angular structure of the diffraction pattern, in particular, to detect anisotropy arising from preferential domain orientations under applied in-plane magnetic fields, the azimuthal intensity distribution $I(\theta)$ is extracted along the diffraction ring. The azimuthal profile is constructed by selecting all pixels within an annular region centered at the Gaussian peak position $\mu$ determined in Section Sup1.2. The annulus half-width is set to 1.2 times the fitted Gaussian width $\sigma$ for each image individually, ensuring that the full intensity distribution of the diffraction ring is encompassed regardless of changes in ring width with field or temperature. The annulus is divided into 360 angular bins (1° resolution), and the mean intensity within each bin is computed. Pixels falling within the beam-stop shadow can optionally be excluded by defining an angular wedge. For the out-of-plane field measurements reported in the main text, this exclusion was not applied as the beam stop does not significantly affect the symmetry analysis at the angular resolution used.

The azimuthal intensity profile $I(\theta)$ is decomposed into its angular Fourier harmonics by computing the one-dimensional discrete Fourier transform:

$$I_n = FFT\{I(\theta)\}$$

where $I_0$ is the DC (mean intensity) component and $|I_n|$ represents the amplitude of the n-fold angular modulation. The normalized harmonic amplitude

$$C_n = \frac{|I_n|}{I_0}$$

quantifies the strength of n-fold symmetry in the diffraction pattern. A dominant $C_2$ component indicates twofold symmetry, as expected when an in-plane magnetic field elongates the domains along one preferred direction, confining the domain width in the perpendicular direction [3].

As a complementary and more noise-robust measure of angular periodicity, the circular autocorrelation function of $I(\theta)$ is computed via the Wiener–Khinchin theorem:

$$C(\Delta\theta) = \frac{IFFT\,\{|FFT\{I(\theta) - \langle I \rangle\}|^2\}}{C(0)}$$

where $\langle I \rangle$ denotes the angular mean intensity and the normalization by $C(0)$ ensures that the autocorrelation is unity at zero lag. This function quantifies the self-similarity of the azimuthal intensity profile upon rotation by an angle $\Delta\theta$. Peaks in $C(\Delta\theta)$ at specific angles directly indicate the presence of angular periodicities in the domain structure: a peak at $\Delta\theta = 180°$ signals twofold symmetry, corresponding to domain elongation induced by an in-plane magnetic field.

The circular autocorrelation is generally more sensitive to weak angular periodicities than the raw Fourier amplitudes. This is because the autocorrelation is computed from the squared magnitudes of the Fourier coefficients (the power spectrum), which integrates coherent periodic contributions while suppressing incoherent broadband noise. As a consequence, a clear peak may appear in $C(\Delta\theta)$ even when the corresponding Fourier harmonic $C_n$ is not prominently visible above the noise floor in the amplitude spectrum. In the main text, the autocorrelation value at $\Delta\theta = 180°$ is used to assess the twofold symmetry of the diffraction pattern induced by in-plane magnetic fields (Figure 7 of the main text).

## Sup2. Detectivity Evaluation by Welch Power Spectral Density Estimation

The detectivity of the magneto-optical diffraction sensing method, defined as the minimum detectable magnetic field change per unit bandwidth [4], is evaluated from the temporal stability of the diffraction maximum position at zero applied field.

A series of 1000 consecutive diffraction pattern images are recorded at zero applied field (and, for comparison, at 20 µT with the same outcome) under standard acquisition conditions (200 ms exposure, 30 dB gain) at room temperature. The time step between consecutive frames is set by the exposure time (200 ms), yielding a sampling frequency of approximately 5 Hz. For each frame, the diffraction maximum position $\mu$ is extracted using the radial profile and Gaussian fitting procedure described in Section Sup1.2. In addition to these standard conditions, series with exposure times of 50–500 ms and camera gains of 30 and 40 dB were recorded, giving 23 series in total. For the noise series, the centre of the diffraction pattern was determined from the mean image of the series and kept fixed, and the radial profile of each frame was fitted within a fixed radial window of 0.75–1.3 R by a Gaussian on a linear baseline. Re-centring the fitting window on the coarse maximum of each individual frame, as done for the field sweeps, adds evaluation noise that increases the apparent detectivity.

The resulting time series $\mu(t)$ is detrended by subtracting a linear fit prior to spectral analysis. This step removes slow monotonic drift, primarily caused by thermal relaxation of the setup, that would otherwise contaminate the low-frequency region of the power spectrum and not represent genuine magnetic field noise. Linear detrending is applied to all datasets.

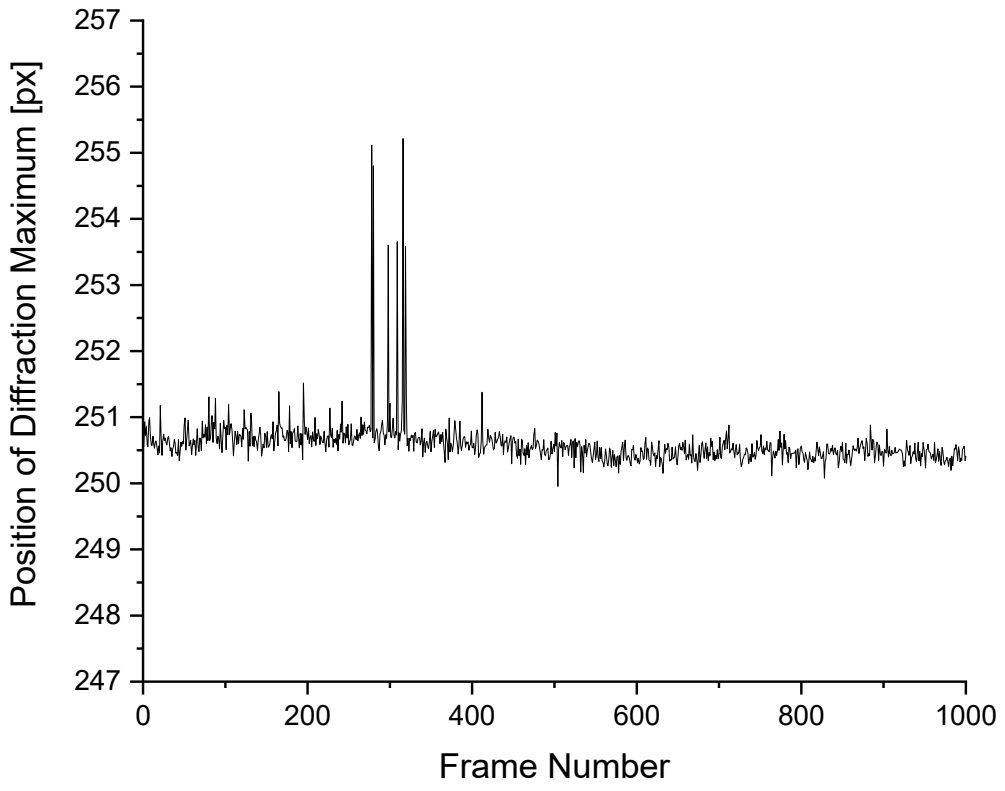

**Figure S3.** Stability of the diffraction pattern and the evaluation of the diffraction pattern maximum position.

The one-sided power spectral density (PSD) of the detrended position fluctuations is estimated using Welch's method [5]. The time series is divided into segments of 256 samples with 50% overlap between adjacent segments. Each segment is tapered with a Hann window, and the periodogram of each segment is computed. The final PSD estimate $P_y(f)$ is obtained by averaging the periodograms over all segments. This averaging reduces the variance of the spectral estimate at the cost of frequency resolution. The segment length of 256 samples and the overlap of 50% are fixed for all datasets reported in this work.

The PSD $P_y(f)$ has units of $\text{px}^2/\text{Hz}$. The amplitude spectral density (ASD) of the position fluctuations is obtained as:

$$\text{ASD}_y(f) = \sqrt{P_y(f)}[\text{px}/\sqrt{\text{Hz}}]$$

Conversion to magnetic field detectivity. The position noise is converted to a magnetic field equivalent by dividing the ASD by the linear sensitivity $S$ (in px/T), which is obtained from the slope of the diffraction maximum position versus magnetic field in the quasi-linear regime:

$$\text{ASD}_B(f) = \frac{\text{ASD}_y(f)}{S} [\text{T}/\sqrt{\text{Hz}}]$$

The quantity $ASD_B(f)$ represents the noise-equivalent magnetic induction (NEMI) at frequency *f* and constitutes the detectivity of the sensing method. The full frequency-dependent detectivity is shown in Figure 6a of the main text. The detectivity is reported as the mean of D(f) between 0.8 and 1.25 Hz, i.e., at f ≈ 1 Hz (Figure 6b). The maximum measurement frequency accessible with the present setup is approximately 5 Hz, limited by the camera exposure time of 200 ms, which does not permit reliable evaluation at the commonly reported 10 Hz benchmark.

The conversion gain of the camera was determined from the photon transfer curve, i.e., from the temporal variance versus the mean signal of each pixel over 60 frames (Figure S4a), yielding $K$ = 0.29 $e^-$/ADU at 30 dB and 0.093 $e^-$/ADU at 40 dB (ratio 3.1, nominal 3.16). At 200 ms exposure, the diffraction ring contains approximately $1.2–1.3 \times 10^6$ photoelectrons per frame. The shot-noise limit of the ring position was obtained from a Monte Carlo simulation of the measured mean frame with Poisson noise as $\sigma_{shot} = 1.86\, w/\sqrt{N}$, where $w \approx 32$ px is the Gaussian width of the ring and $N$ the number of photoelectrons in the ring. The measured per-frame scatter of the ring position, obtained as the standard deviation of the differences between consecutive frames divided by $\sqrt{2}$, exceeds $\sigma_{shot}$ by a factor of 1.6–2.0 at 50–200 ms exposure (Figure S4b) and decreases with the exposure time approximately as $t^{-1/2}$ (Figure S4c). The position noise is therefore dominated by the photon statistics, with smaller contributions of the read noise, residual laser fluctuations, and mechanical vibrations; at 500 ms exposure, the ratio increases to 2–2.7 owing to slow drifts.

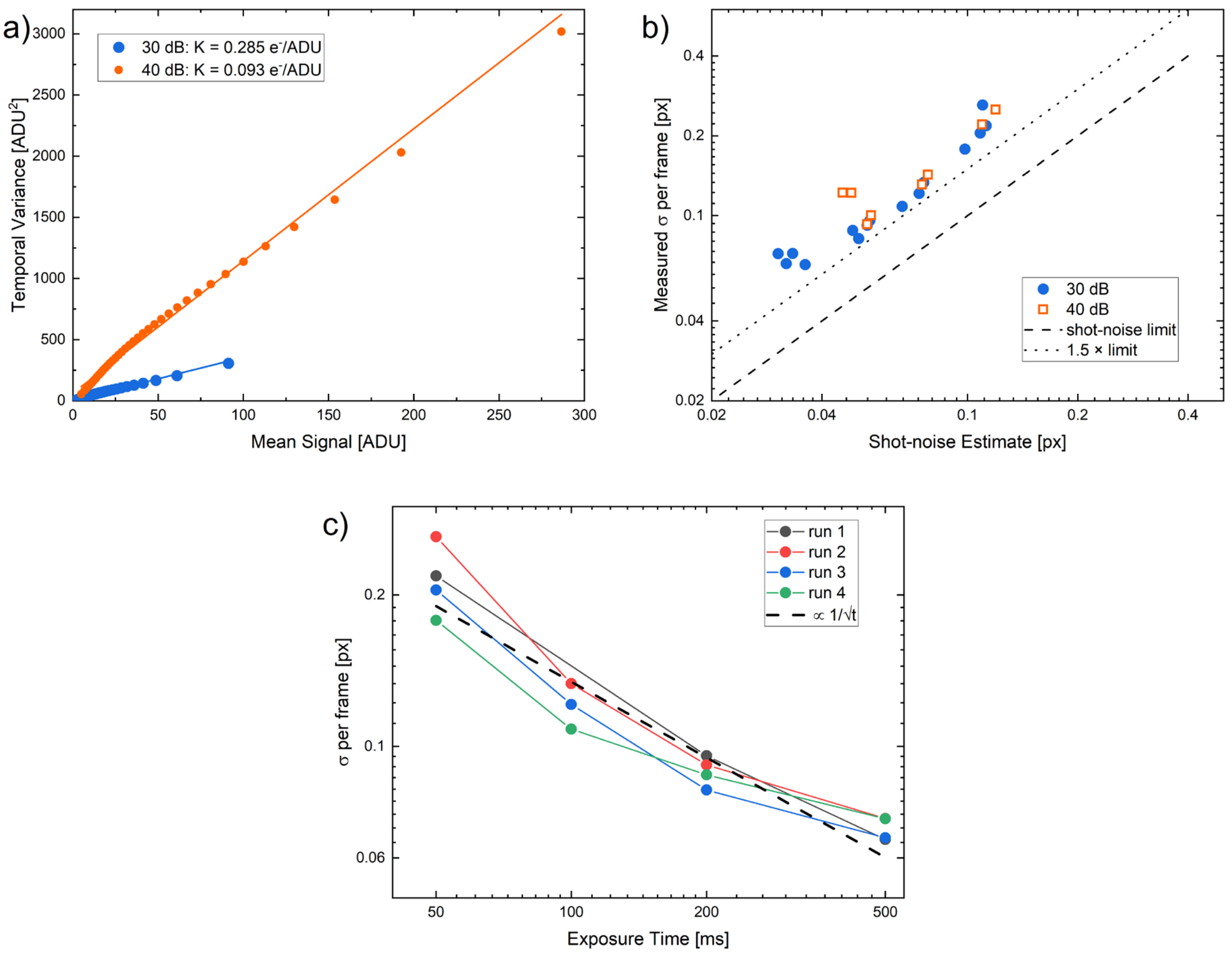

**Figure S4.** Photon budget of the ring-position readout. a) Photon transfer curve (temporal variance versus mean signal per pixel) at 30 and 40 dB gain with linear fits giving the conversion gain. b) Measured per-frame scatter of the ring position versus the shot-noise limit for all noise series. c) Per-frame scatter versus exposure time at 30 dB gain together with the shot-noise limit.

*Temperature-equivalent noise.* Since the zero-field ring radius serves as the thermometer, the position noise can equally be expressed as temperature noise, $D_T = \mathrm{ASD}/(R \cdot T_{rel})$, with the relative temperature coefficient $T_{rel} = (1/R_0)dR_0/dT = 0.044\ °C^{-1}$ at 24.8 °C, taken from the cubic calibration of Figure S5a. For the 11 series with 100–200 ms exposure, $D_T = 3.9 \pm 0.4\ \mathrm{mK}/\sqrt{\mathrm{Hz}}$ at 1 Hz, and the minimum of the Allan deviation is 2.4–4.7 mK. Since the sample temperature was not stabilized during the noise series, the real fluctuations of the room temperature are included, and the values represent an upper bound. The field and the temperature noise are not independent, as both are derived from the same ring radius.

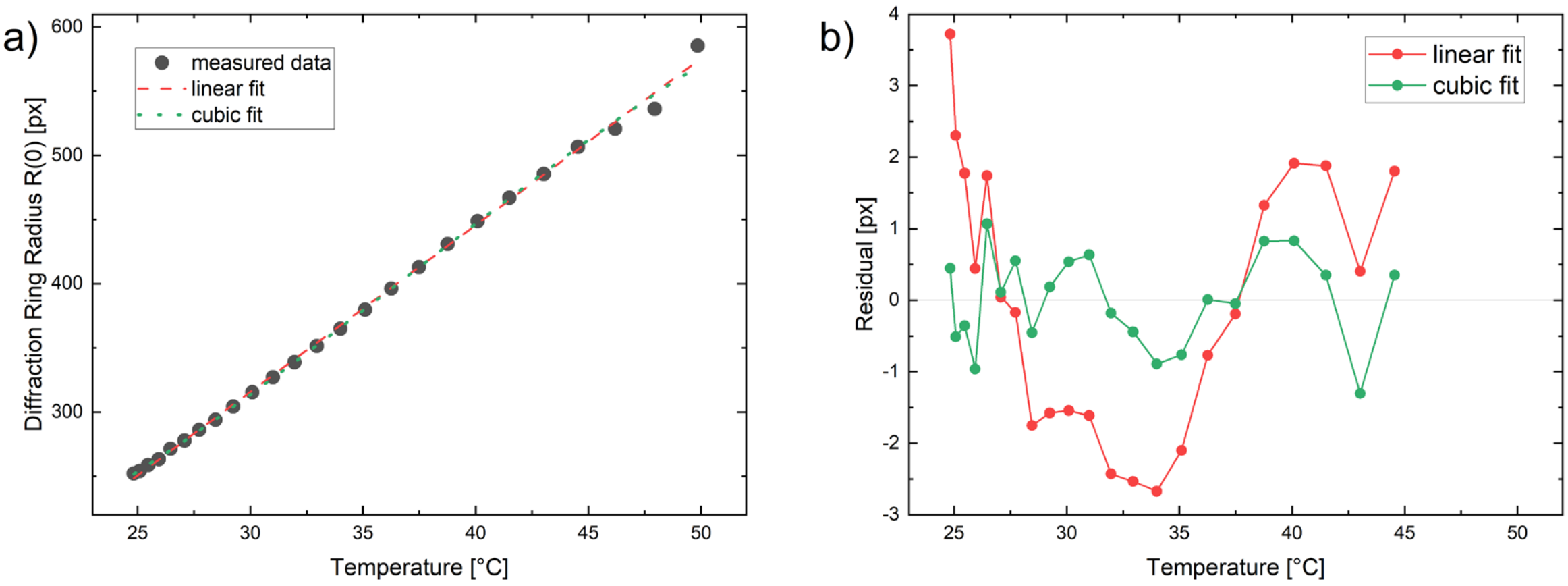

**Figure S5.** Temperature dependence of the zero-field ring radius. a) Ring radius versus temperature with linear and cubic fits. b) Residuals of the linear and cubic fits.

*Allan deviation and intensity independence.* The overlapping Allan deviation of the six series with 200 ms exposure reaches its minimum of 20–35 nT at averaging times of a few seconds, above which the drift of the setup dominates (Figure S6a). For the series at 30 dB and 200 ms, the total intensity of the diffraction pattern fluctuates by 2.4 % RMS, including step-like jumps of the laser intensity of 3–5 %, while the ring position remains uncorrelated with the intensity (correlation coefficient −0.06, Figure S6b).

## Sup3. Numerical Simulation of the Influence of the Illuminated Area

### Sup3.1. Model

The diffraction from a labyrinth domain pattern was simulated numerically to determine how many domain periods have to be illuminated for a well-defined diffraction ring. The labyrinth state was generated by the Swift–Hohenberg equation [6], which is a standard model of modulated phases with a preferred wavelength [7, 8]. The equation was integrated with a semi-implicit pseudo-spectral scheme on a periodic grid ($\varepsilon = 0.35$, time step 0.3, 150 steps) starting from random initial conditions, and the local out-of-plane magnetization was obtained as $m_z = \mathrm{sign}(u)$. This yields an isotropic labyrinth pattern with a fill factor of 0.50 (Figure S7a). In the crossed polarizer–analyzer configuration, the field transmitted by the analyzer is proportional to the polar Kerr rotation and thus to the local magnetization, $E \propto m_z \cdot A$, where $A$ is a circular aperture representing the illuminated spot. Constant contributions, such as the residual transmission of the analyzer or a net magnetization at a finite field, add only to the zeroth order, which is blocked by the beam stop, and were omitted.

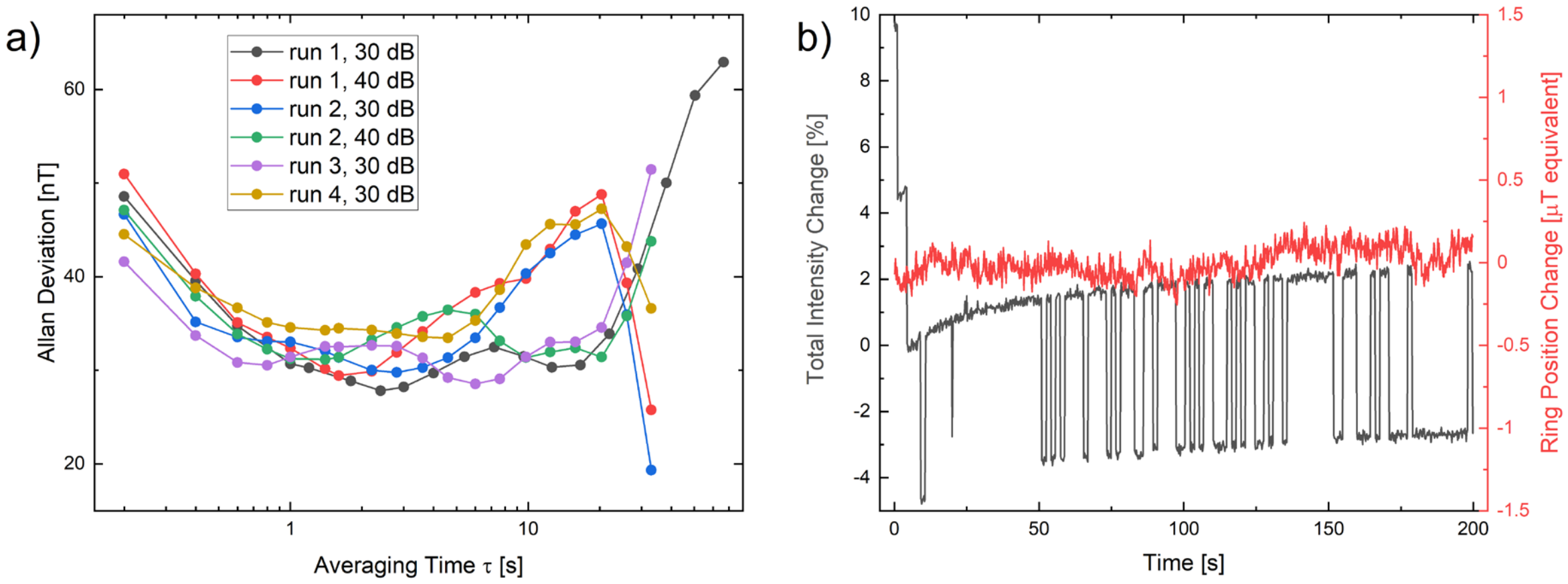

**Figure S6.** Long-term stability and intensity independence of the ring position at room temperature. a) Overlapping Allan deviation of the ring position, converted to field, for six series at room temperature with 200 ms exposure and two camera gains. b) Total intensity of the diffraction pattern and ring position (converted to field) for the series at 30 dB and 200 ms. The ring position is uncorrelated with the intensity fluctuations.

### Sup3.2. Evaluation and Results

For the lens-based configuration, the recorded pattern corresponds to the far-field intensity, $|FT\{E\}|^2$, computed by a fast Fourier transform on a grid of 1024 × 1024 points with $\Lambda$ = 16 grid points. The number of periods $N$ within the spot diameter, was varied between 2 and 55. For each $N$, 52 independent realizations were obtained from non-overlapping regions of 13 independently generated labyrinth patterns of 2048 × 2048 points, and each pattern was evaluated in the same way as the experimental data (Section Sup1.2). The scatter of the fitted ring position between the realizations, converted into pixels using the experimental ring radius of 250 px, the shift of the mean ring position, and the median ring width are shown in Figure S7b,c.

For a small number of periods, the diffraction pattern consists of a few speckles and does not form a continuous ring (Figure S7a). With increasing $N$, the ring becomes continuous, its width approaches the intrinsic width given by the distribution of local periods in the labyrinth, and the finite-size shift of the maximum towards smaller radii vanishes. At 10 periods, the ring width still exceeds the intrinsic width by about 30 % and the maximum is shifted by about 0.2 % of the radius (0.4 px). For fewer periods, both effects increase rapidly, so that approximately 10 periods across the spot represent the practical lower limit. Since the finite-size shift depends on the spot size, the calibration must be performed with the same illumination geometry as the measurement. The configuration-induced scatter of the ring position decreases approximately inversely with the number of periods, from about 1.8 px for 10 periods to 0.4 px for 55 periods, which approximately corresponds to the 1 mm spot used in the experiments (Figure S2). The experimentally observed reproducibility of 1–2 px is therefore not limited by the stochastic domain configuration.

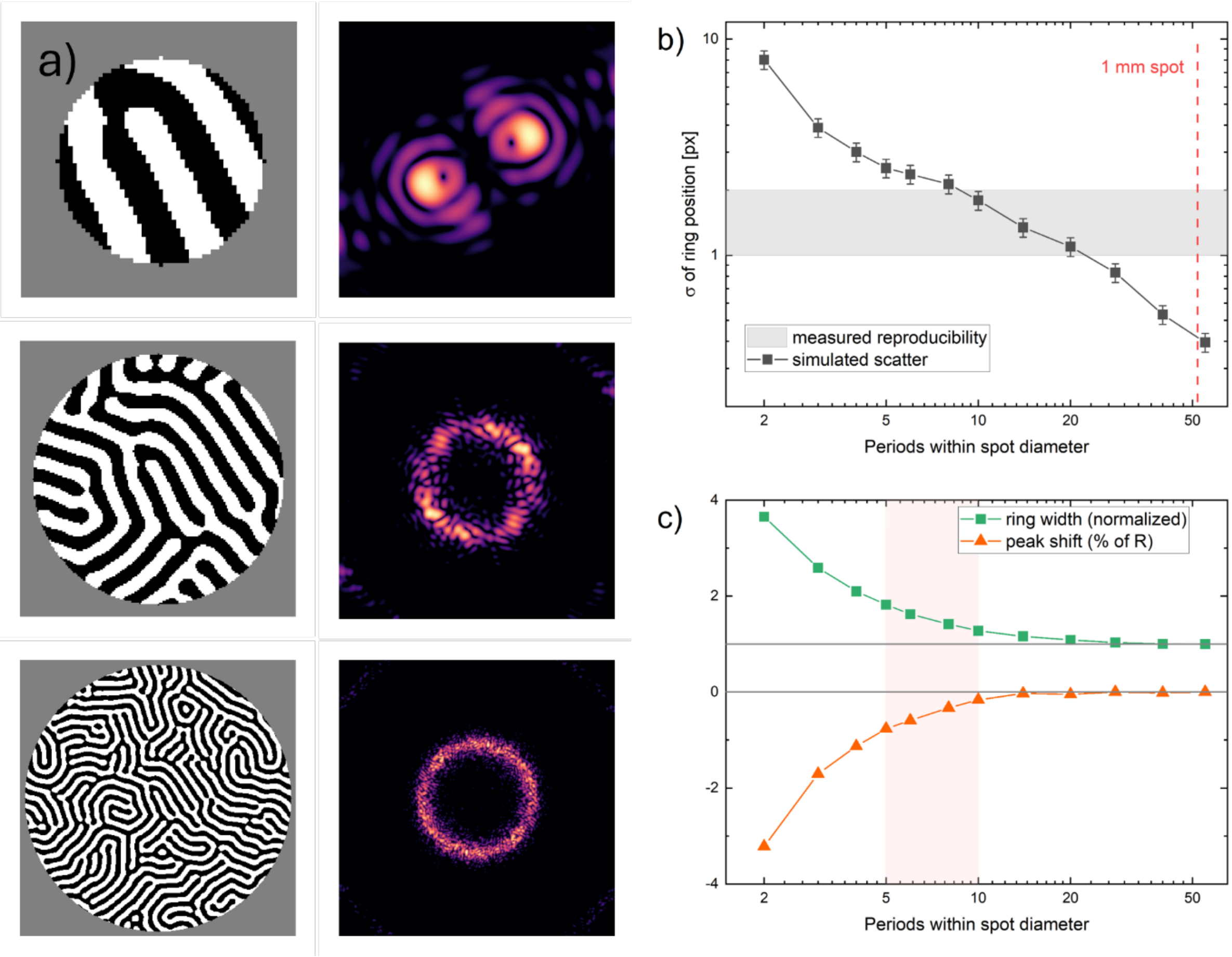

**Figure S7.** Simulated influence of the illuminated area on the diffraction ring. a) Simulated labyrinth domain patterns within circular spots containing 3, 10, and 28 domain periods across the diameter (left) and the corresponding far-field diffraction patterns (right, logarithmic intensity scale). b) Scatter of the fitted ring position between independent domain configurations, converted to pixels for the experimental ring radius of 250 px, in dependence on the number of periods within the spot diameter. The gray band marks the experimental reproducibility of 1–2 px, the dashed line the 1 mm spot used in the experiment. c) Median ring width normalized to its value for 55 periods and shift of the mean ring position relative to 55 periods.

## Sup4. Homogeneity of the Magnetic Field and Non-Uniform Fields

The non-uniformity of the out-of-plane field was calculated for the air coil (inner diameter 3 cm, length 6 cm), approximated by a uniform cylindrical current sheet, by integrating the exact field of circular current loops along the coil length. The sample is placed at the end face of the coil, where the field amounts to 0.54 of its value at the coil center. Within the film plane, the out-of-plane component deviates from its value on the axis by $4 \times 10^{-6}$ at the edge of the illuminated spot (0.5 mm) and by $1.9 \times 10^{-4}$ at the corner of the sample (3.6 mm), i.e., by less than 1 nT within the spot at the largest applied field of 200 µT. At the coil end, the field lines diverge, so that a radial in-plane component appears off the axis, which amounts to 1.7 % of the out-of-plane field at the edge of the spot (3.4 µT at 200 µT). This component is radially symmetric, vanishes on the axis, and is three orders of magnitude below the in-plane fields at which the domain pattern becomes anisotropic, so that it does not affect the measurement. Along the coil axis, however, the field decreases by 6.8 % per mm. Since the coil was calibrated with the gaussmeter at the sample position, this gradient does not change the calibration itself, but an axial offset between the active element of the Hall probe and the film directly scales the field values. An offset of 0.5 mm corresponds to 3.4 %. This contribution is included in the uncertainty budget (Table ST2).

The non-uniformity of the in-plane field was calculated in the same way for the pair of coaxial coils (winding radius 2.0–7.5 cm, axial winding width 2.5 cm, center-to-center separation 6.5–7.5 cm). Within the illuminated spot, the relative deviation of the field from its central value is below $1.4 \times 10^{-4}$. At the largest in-plane field of 16 mT, the field therefore varies by less than 2 µT across the spot, which is below the in-plane field resolution of approximately 10 µT. The dominant uncertainty of the in-plane field is instead the alignment of the coils. A tilt $\theta$ of the coil axis with respect to the film plane, or an angular offset between the two coils, which tilts the resulting field axis by about half of this offset, produces a parasitic out-of-plane component of approximately 28 µT at 16 mT for a tilt of 0.1°. Since this is comparable to the out-of-plane field range of the film, the parasitic component was determined and subtracted for each in-plane field setting.

## Sup5. Comparison with Established Magnetometers

Table ST1 compares the presented sensor with established magnetometers and with contactless magneto-optical sensors. The listed values originate from different devices, bandwidths, and measurement conditions, and the table serves as an orientation.

In terms of detectivity, the present proof-of-concept with ~30 $\mathrm{nT}/\sqrt{\mathrm{Hz}}$ is not competitive with optimized TMR sensors, fluxgates, or optically pumped magnetometers, which reach the $\mathrm{pT}/\sqrt{\mathrm{Hz}}$ to $\mathrm{fT}/\sqrt{\mathrm{Hz}}$ range [9-12]. It lies in the range of the best semiconductor Hall sensors [13] and below the value reported for the contactless magneto-optical indicator-film approach based on garnets, for which a field noise level of 0.15 $\mathrm{µT}/\sqrt{\mathrm{Hz}}$ has been reported [14]. The comparison is intended to position the method rather than to compete with optimized sensors, since the present values were obtained with standard laboratory components. The distinctive properties of the diffraction readout are of a different nature. The sensing element is a passive thin film without electrical contacts, providing complete galvanic isolation, and the same element delivers the out-of-plane field, the in-plane field axis, and the temperature from a single type of measurement. In contrast to the indicator-film approach, neither a magneto-optical microscope nor a modulation of the sample magnetization by an alternating field is required, and the evaluation reduces to the position and the azimuthal distribution of a single diffraction ring. The temperature noise of the indicator-film approach (0.4 $\mathrm{mK}/\sqrt{\mathrm{Hz}}$ [14]) is considerably lower than the temperature resolution of 0.1 °C obtained here, which is, however, limited by the pixel precision of the evaluation and by the temperature stability of the sample holder rather than by the method itself.

The path towards a higher performance is mainly connected with the readout. Since the position noise is within a factor of two of the photon shot-noise limit (Section Sup2), it is reduced mainly by increasing the detected light, while a cooled camera and vibration isolation are of secondary importance, and the sensitivity in px/µT, which scales with the ring radius on the detector, can be increased by the optical geometry or a larger detector. On the material side, stacks with a lower saturation field provide a steeper response of the domain period to the field, at the cost of a smaller operating range.

**Table ST1.** Comparison of the presented sensor with established magnetometers and contactless magneto-optical sensors. Detectivities are given at approximately 1 Hz unless stated otherwise.

| Sensor principle | Readout | Detectivity | Field range | Contact-less | Simultaneous quantities | Ref. |
|---|---|---|---|---|---|---|
| Hall effect (semiconductor) | electrical | ~30 nT/$\sqrt{}$Hz – 1 µT/$\sqrt{}$Hz | µT – T | no | B (one axis per element) | [13, 15] |
| AMR / GMR | electrical | ~0.1 – 300 nT/$\sqrt{}$Hz | nT – mT | no | B | [4, 16] |
| TMR | electrical | ~1 – 40 nT/$\sqrt{}$Hz; < 1 pT/$\sqrt{}$Hz with flux concentrators | nT – mT | no | B | [9, 10] |
| Fluxgate | electrical, excitation coil | ~1 pT/$\sqrt{}$Hz (laboratory) – ~1 nT/$\sqrt{}$Hz (micro-fluxgate) | nT – mT | no | B vector | [11] |
| Optically pumped (SERF) | optical, heated vapor cell | ~10 fT/$\sqrt{}$Hz | $\lesssim$ nT around zero field | partly | B | [12] |
| NV centers in diamond (ensemble) | optical and microwave | ~pT/$\sqrt{}$Hz – nT/$\sqrt{}$Hz | broad | partly | B vector, T | [17] |
| Garnet Faraday sensor, bulk crystal with flux concentrators | optical, polarimetric intensity | 1.4 pT/$\sqrt{}$Hz (at 1 kHz) | – | yes | B | [18] |
| Garnet multi-domain film, intensity of diffraction orders | optical, intensity | n/a (0.3–42 mT range, 1 % linearity) | mT | yes | B | [19, 20] |
| Garnet indicator film, real-space imaging | optical, polarization camera, AC field modulation | 0.15 µT/$\sqrt{}$Hz<br>0.4 mK/$\sqrt{}$Hz | $\lesssim$ 1 mT | yes | B_OOP, T (spatially resolved) | [14] |
| **Labyrinth-domain diffraction geometry (this work)** | **optical, ring position and azimuth, single frame** | **~30 nT/$\sqrt{}$Hz**<br>**ΔT < 0.1 °C** | **0 – ~0.2 mT (material-dependent)** | **yes** | **B_OOP, IP field axis, T** | **–** |

## Sup6. Operating Range, Field Polarity, and Material Considerations

### Sup6.1. Operating Range

The operating temperature window of 25–50 °C is set by the current limit of the Peltier supply in the present setup, not by the method. The diffraction signal persists as long as the film remains in the multi-domain state with perpendicular anisotropy, i.e., up to the spin-reorientation transition, which lies above 50 °C for the present stack. The accessible field range is limited by the saturation field of the film, of the order of hundreds of µT for our used sample. Both the temperature window and the field range can be shifted by the thickness and composition of the magnetic layer [21], so that the sensing element can be designed for a given application. For applications in which galvanic isolation is not required, the field range can be further extended by operating the sensor as a null detector at a fixed working point with a compensation coil.

### Sup6.2. Field Polarity

The in-plane field axis is determined only modulo 180° (Figure S8), and the out-of-plane response is symmetric with respect to the field polarity. This is an intrinsic property of the readout, since the domain pattern and, therefore, also its diffraction pattern is invariant under field reversal. The same type of ambiguity is known from anisotropic magnetoresistive sensors, whose response depends on the square of the cosine of the magnetization angle, and which therefore require biasing, e.g., by barber-pole structures, or set/reset pulses to determine the sign of the field. Analogously, the polarity can be determined by superimposing a known bias field, which the measured field either increases or decreases, thereby changing the ring radius accordingly. For the out-of-plane field, the bias field also moves the operating point into the quasi-linear regime, similarly to magnetoresistive sensors with a symmetric, quadratic field response [22]. Without such a bias, the method is suitable for applications in which the field axis and magnitude are of interest, such as the determination of the field orientation of a known source, the detection of the axis of an alternating field, or current sensing with a known current direction.

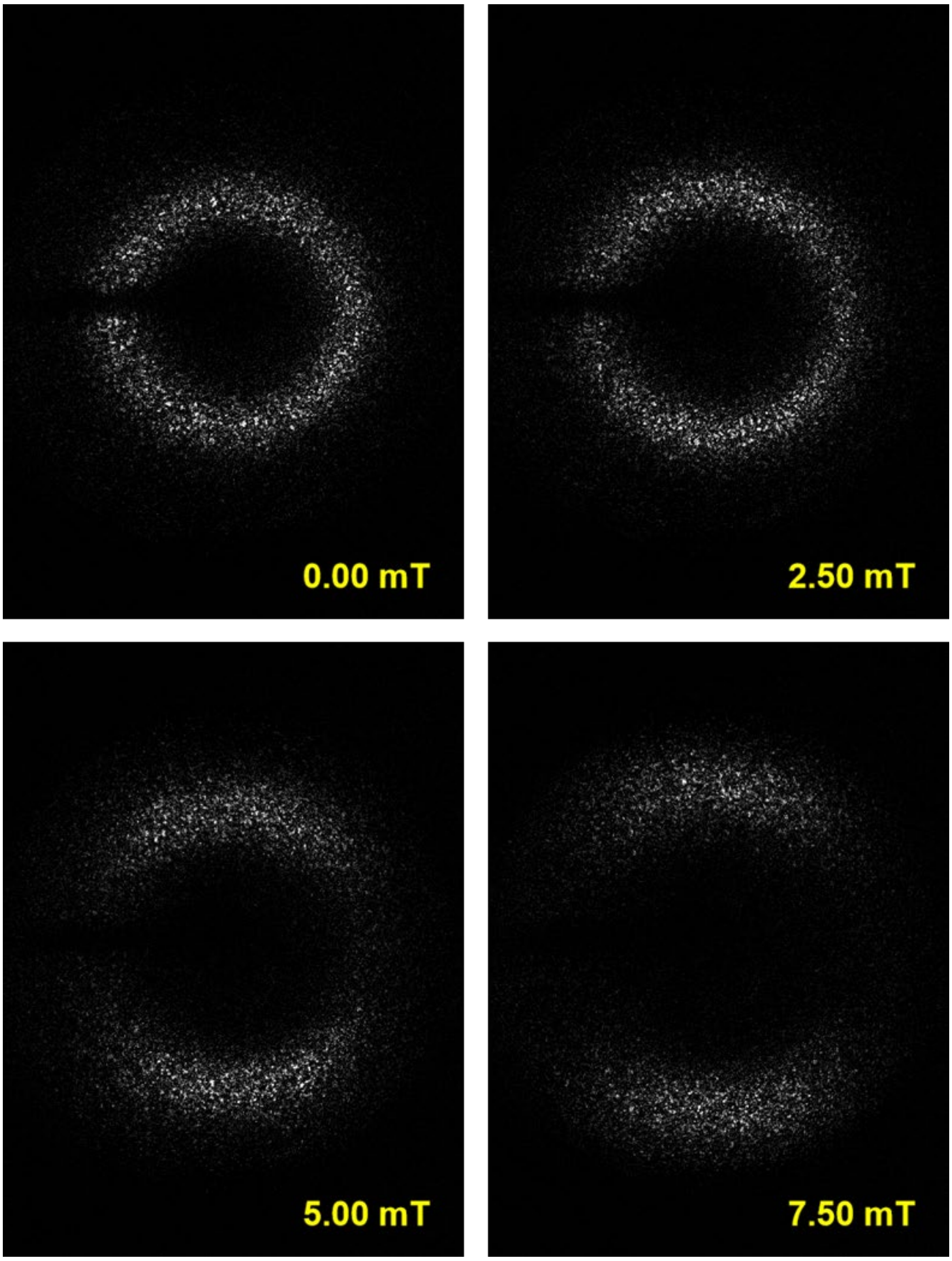

**Figure S8.** Diffraction patterns at 30 °C with increasing in-plane magnetic field amplitude, indicating the change in the pattern symmetry.

### Sup6.3. Influence of the Layer Stack and the Substrate

The position of the diffraction ring is determined by the grating condition, i.e., by the wavelength and the domain period only. The thin-film stack and the substrate influence the reflectance and the magnitude of the Kerr signal through multiple reflections within the layers, and thus the intensity of the ring, but they do not change the lateral periodicity of the magneto-optical modulation and therefore cannot shift the ring position. Since the Si substrate is opaque at the wavelength of 520 nm, with an absorption length of the order of 1 µm, no light reflected from the back side of the substrate reaches the detector, and the substrate thickness plays no role. Static contributions of the optical system, such as scattering at the sample surface or interference within the setup, are independent of the magnetic state and are removed by the background image recorded in the saturated state (Section Sup1.1). Moreover, since the field is determined from the relative change of the ring position with respect to the calibration, a constant systematic offset of the ring position would cancel out.

### Sup6.4. Material Trade-Offs and Long-Term Stability

Bi-doped iron garnets, which are commonly used in magneto-optical sensors and indicator films [14, 19], exhibit a large Faraday rotation and are transparent at the operating wavelengths, but they are grown as micrometer-thick epitaxial films on lattice-matched garnet substrates at high temperatures. Metallic ultrathin films provide a considerably weaker magneto-optical signal, since the polar Kerr rotation of a nanometer-thick ferromagnetic layer is small, and the diffraction contrast is correspondingly lower. On the other hand, the stack is deposited by room-temperature sputtering on standard Si substrates, it is compatible with semiconductor technology, and its perpendicular anisotropy, coercivity, and domain period are adjusted by the layer thicknesses and composition [21]. The low coercivity and the saturation field in the range of hundreds of µT make the present stack sensitive in the µT range, while the temperature dependence of the interfacial anisotropy [23] provides the temperature readout. The latter is, at the same time, the main drawback of the material for pure field sensing, since the field and temperature responses must be decoupled by calibration. Regarding the long-term stability, CoFeB/MgO stacks with perpendicular anisotropy form the basis of magnetic tunnel junctions for non-volatile memories [24], and the metallic layers of the present stack are protected against oxidation by the MgO capping layer. Since the film was not annealed, the operating temperature has to remain well below the annealing temperatures of a few hundred °C [25]. Repeated measurements over one month reproduced the diffraction maximum position within a few pixels without a degradation of the diffraction signal, the reproducibility being limited mainly by setting the sample holder to an identical temperature within 0.1 °C. We stress that the decisive element of this work is the diffraction readout, which is not bound to a specific material. The material determines only the operating parameters of the sensor.

## Sup7. Correction of the Parasitic Out-of-Plane Field Component

An out-of-plane component of the in-plane electromagnetic field, arising from a small geometric tilt of the coil axis, is present in the setup. It manifests as an asymmetry of the diffraction maximum position when the out-of-plane field is swept at a fixed in-plane field value (Figure S9a). For each in-plane field setting, this parasitic offset was extracted as the out-of-plane field value at which the diffraction attains its maximum value. The obtained offsets were subtracted from the field axis prior to the analysis. As the correction is a pure offset along the out-of-plane axis, it does not affect the conclusions drawn from the in-plane response.

## Sup8. Validation of the Calibration

The zero-field ring radius $R_0$, evaluated from all frames with $|B| \leq 3$ µT of each field sweep, depends linearly on the temperature with a slope of 13.0 px/°C (coefficient of determination 0.9995, RMS deviation 1.8 px), and a cubic polynomial reduces the RMS deviation to 0.64 px (Figure S5a,b).

The accuracy of the two-step calibration was tested by a leave-one-out cross-validation. Each of the sweeps was in turn removed, the calibration functions were determined from the remaining sweeps, and the removed sweep was reconstructed, i.e., its temperature from the zero-field radius and the field from the ring radius at fields between 30 µT and 85 % of the field at which the ring disappears (Figure S10a,b). Lower fields were excluded, since the quadratic response provides only a small sensitivity there. With the calibration functions of Section 3.3 of the main text, the temperature is reproduced with an RMS error of 0.15 °C and the field with an RMS error of 4.9 µT (median absolute error 3.7 µT). With higher-order polynomial calibration functions, the errors decrease to 0.06 °C and 3.8 µT (median 2.3 µT). These values represent the accuracy of the calibration, which is limited by the sweep-to-sweep reproducibility of 1–2 px and by the reference thermocouple and Gaussmeter.

Without the temperature correction, a temperature change is misinterpreted as a field change. The corresponding cross-sensitivity, given by the ratio of the temperature and field coefficients of the ring radius at a given bias field, decreases from approximately 19 µT/°C at 30 µT to approximately 8 µT/°C above 60 µT (Figure S10c). A temperature stability or correction of the order of 0.1 °C is therefore required for field measurements at the µT level, which is provided by the zero-field radius as temperature reference.

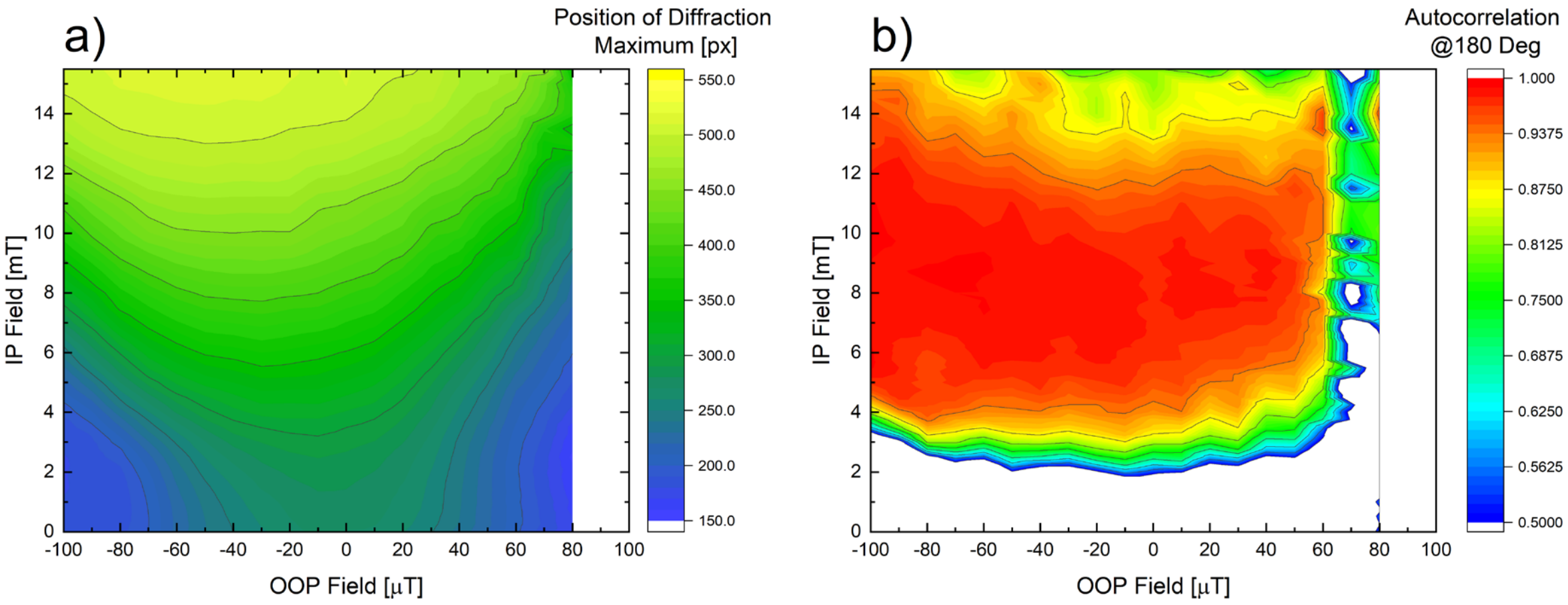

**Figure S9.** a) Position of the diffraction maximum versus in-plane and out-of-plane field at 30 °C. The asymmetry along the out-of-plane direction results from a slight tilt of the in-plane magnet, which produces a parasitic out-of-plane component. b) Circular autocorrelation at 180° for the same measurement, revealing the twofold symmetry of the diffraction pattern versus the in-plane field.

*Uncertainty budget.* Table ST2 summarizes the contributions to the uncertainty of the field and temperature values. The empirical calibration accuracy from the leave-one-out test contains the reproducibility of the ring position, the temperature stability, and the residual field offset, whereas the absolute accuracy of the field scale is set by the gaussmeter used for the coil calibration (Lake Shore, model 6010). The Peltier module (TEC1-071080) determines only the stability of the temperature set point, and the temperature values refer to the thermocouple reading.

**Table ST2.** Uncertainty budget of the out-of-plane field and the temperature (standard uncertainties).

| Contribution | Basis | Field (µT) | Temperature (°C) |
| --- | --- | --- | --- |
| Gaussmeter (coil calibration) | ±0.25 % of reading ±3 counts (1 count = 1 µT, 30 G range), rectangular | 1.8 (at 100 µT) | – |
| Coil current source (Keithley 2461) | current setting/readback | 0.1 | – |
| Residual field offset | scatter of the fitted symmetry offset | 1.0 | – |
| Ring-position reproducibility | 1–2 px; 1.4 px/µT, 13 px/°C | 0.7–1.4 | 0.08–0.15 |
| Temperature stability of the set point | ≈ 0.1 °C (Peltier TEC1-071080)<br>8–19 µT/°C if uncorrected | corrected | 0.06 |
| Position noise | 31 $nT/\sqrt{Hz}$, 1 s averaging | 0.03 | 0.004 |
| Calibration accuracy (leave-one-out, RMS) | includes reproducibility, stability, offset | 4.9 (3.8) | 0.15 (0.06) |
| **Combined** | **Quadrature sum of leave-one-out and instrument contributions** | **5.3 (4.3)** | **0.15 (0.06)** |

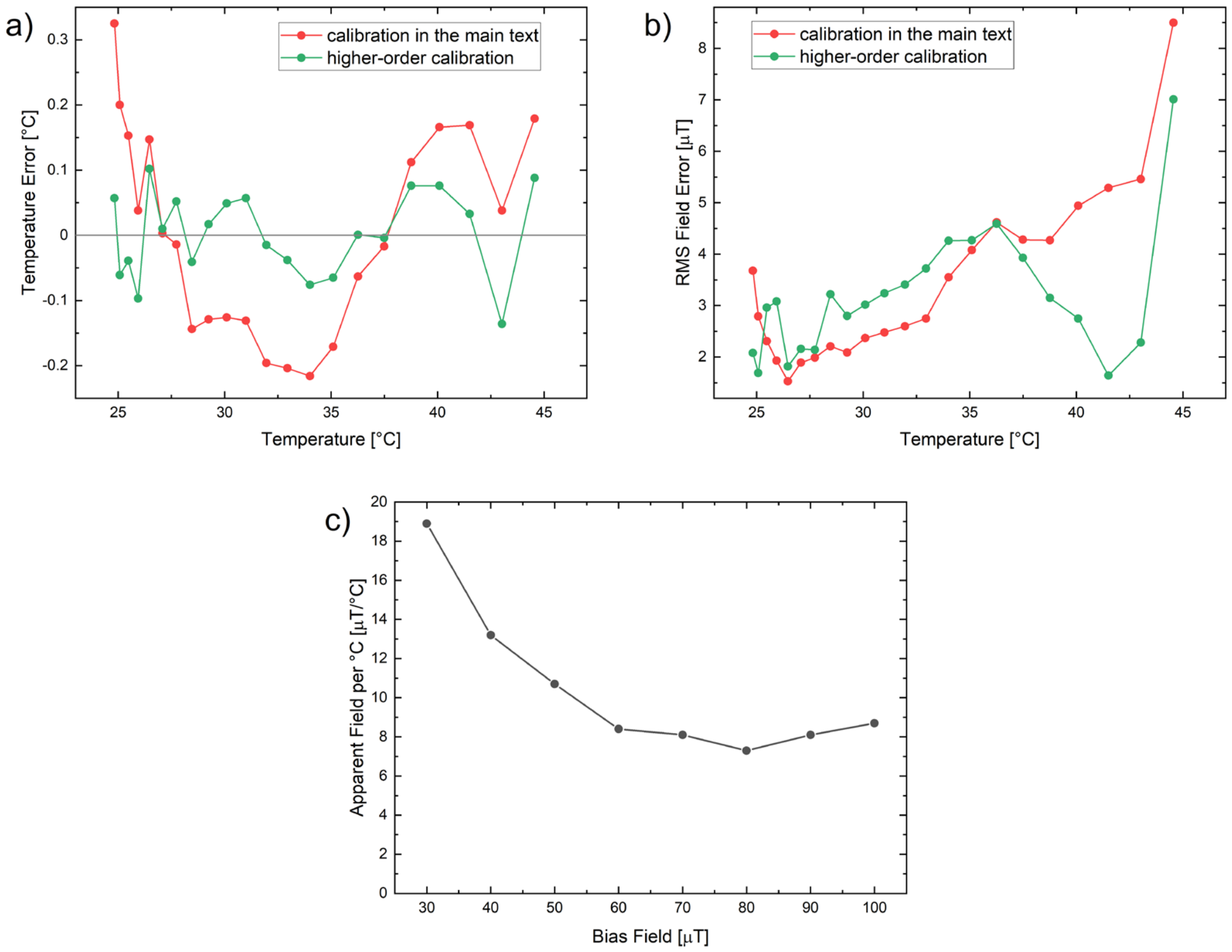

**Figure S10.** Validation of the two-step calibration. a) Leave-one-out reconstruction: temperature error of each sweep. b) RMS field error of each sweep. Both panels compare the calibration

functions of the main text with higher-order calibration functions. c) Cross-sensitivity, i.e., the apparent field change per °C without temperature correction, versus the bias field.

## Sup9. Quantitative Evaluation of the In-Plane Response

The in-plane field series recorded at zero out-of-plane field at different temperatures were evaluated with a fixed centre determined from the zero-field image. The radial profile was fitted by a Gaussian and the azimuthal intensity $I(\phi)$ within the annulus was fitted by $c_0 + c_1 \cos \phi + s_1 \sin \phi + c_2 \cos 2\phi + s_2 \sin 2\phi$. The twofold anisotropy is $A_2 = (c_2^2 + s_2^2)^{1/2}/c_0$.

At zero in-plane field, the labyrinth exhibits a residual anisotropy of $A_2$ = 0.02–0.06 with a random axis, whereas with increasing in-plane field the ring intensity concentrates into two opposite segments (Figure S8). Between 1 and 2.5 mT, $A_2$ increases nearly linearly with a slope of 0.12–0.13 $mT^{-1}$ for all investigated temperatures (Figure S11a), and it reaches approximately 0.6 at 6–8 mT. Above 2 mT, the anisotropy axis is fixed at 89–91° in the camera frame with a standard deviation of 1.0–1.3° over all field steps (Figure S11b). Simultaneously, the ring radius increases by 3–13 % at 2 mT and by up to 90 % at 12 mT, i.e., the in-plane field reduces the domain period, in contrast to the out-of-plane field, which increases it (Figure S11c). The change of the twofold Fourier component relative to zero field exceeds three times the per-frame noise already at 0.25–0.5 mT, while the field-induced anisotropy exceeds the residual value above approximately 1 mT (Figure S11d). The sign of the radius change and the anisotropy therefore distinguish the in-plane from the out-of-plane field component. Since the in-plane field was applied along a single direction, the angular response to a rotating in-plane field is not covered by the present data.

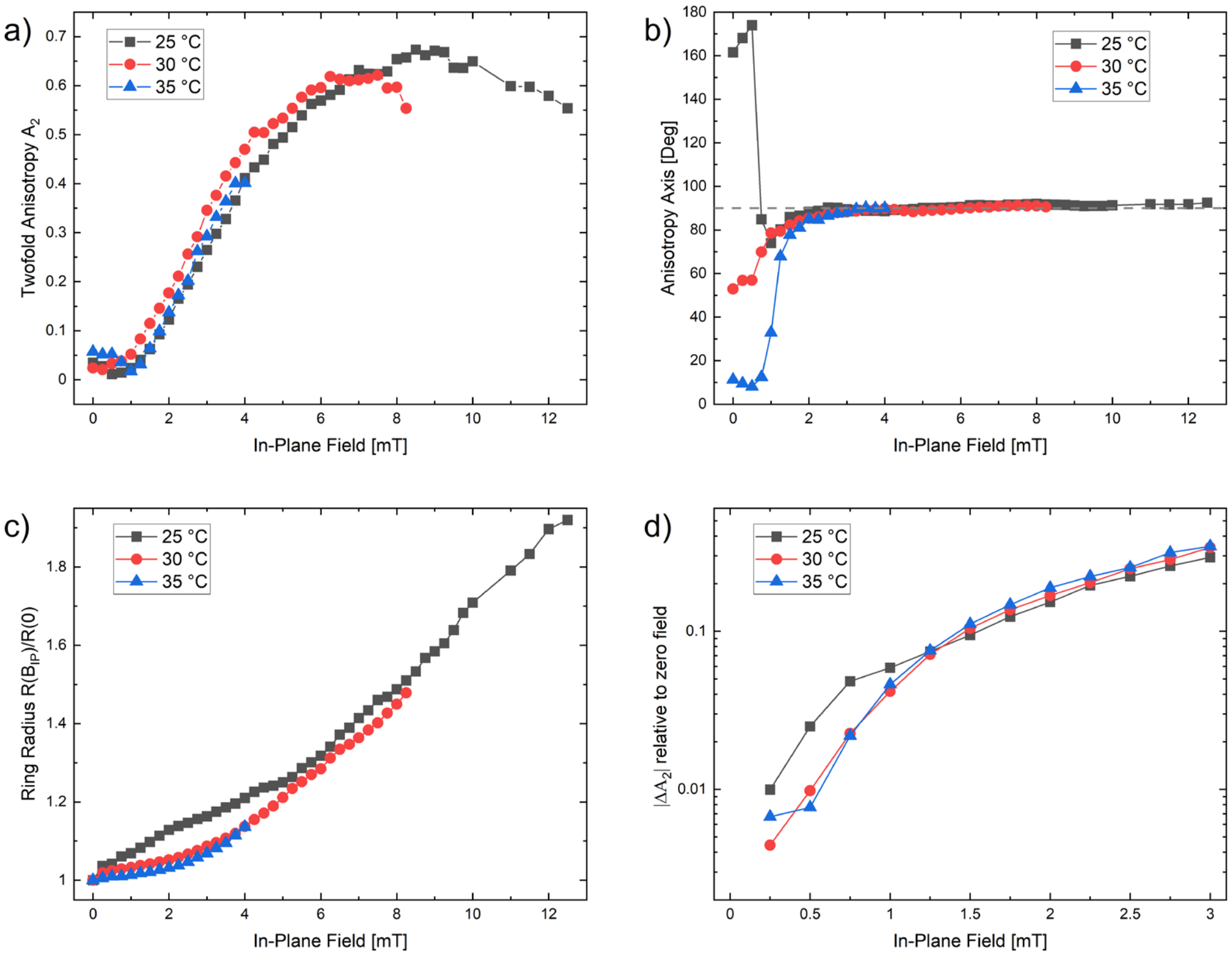

**Figure S11.** Quantitative in-plane response at zero out-of-plane field. a) Twofold anisotropy $A_2$ of the azimuthal ring intensity. b) Anisotropy axis in the camera frame. c) Ring radius relative to its value at zero in-plane field. d) Change of the twofold Fourier component relative to zero in-plane field at low fields.

## Sup10. Characteristics of the Proof-of-Concept

Table ST3 summarizes the characteristics of the present proof-of-concept obtained with the Ta/CoFeB/MgO film, the camera readout at 30 dB gain, and the laboratory setup described in Section 2 of the main text. The values describe the method under laboratory conditions with non-optimized components.

**Table ST3.** Characteristics of the magneto-optical diffraction readout in the present proof-of-concept.

| Quantity | Value | Remark |
| --- | --- | --- |
| **Out-of-plane field** | | |
| Field range | 0–75 µT (25 °C), 0–157 µT (45 °C) | |
| Sensitivity | 1.4 px/µT | quasi-linear regime, 25 °C |
| Detectivity at 1 Hz | $31 \pm 3$ nT/$\sqrt{\text{Hz}}$ | room temperature |
| Minimum Allan deviation | 20–35 nT | |
| Calibration accuracy (RMS) | 4.9 µT (3.8 µT) | linear (higher-order) calibration |
| Hysteresis | < 1 px | increasing vs. decreasing field |
| **Temperature** | | |
| Range | 25–50 °C | calibrated range |
| Sensitivity | 13 px/°C | zero field |
| Equivalent noise at 1 Hz | ≈ 4 mK/$\sqrt{\text{Hz}}$ | upper bound |
| Calibration accuracy (RMS) | 0.15 °C (0.06 °C) | linear (higher-order) calibration |
| **In-plane field** | | |
| Anisotropy $A_2$ | 0.02–0.06 at 0 mT, ≈ 0.6 at 6–8 mT | twofold azimuthal component |
| Axis stability | ±1.3° | above 2 mT |
| Field resolution | ≈ 10 µT | Range 1–2.5 mT |
| **Readout** | | |
| Bandwidth | ≈ 2.5 Hz | 200 ms exposure |
| Intensity dependence | none detected | correlation −0.06 |
| Observables | ring radius, $A_2$ and axis | single camera frame |